%% file: main.tex
\pdfoutput=1
\documentclass[letterpaper,twocolumn,10pt]{article}
\usepackage{usenix-2020-09}

\usepackage{graphicx}
\usepackage{amsmath,amssymb}
\usepackage[normalem]{ulem}
\usepackage{pifont}
\usepackage{subfig}
\usepackage{makecell}
\usepackage{multirow}
\usepackage{booktabs}
\usepackage{tabularx}
\usepackage{siunitx}
\usepackage{colortbl}
\usepackage{xspace}
\usepackage{enumitem}
\usepackage{cleveref}

\crefname{section}{§}{§§}
\Crefname{section}{§}{§§}

\newcommand{\PHM}[1]{\noindent\textbf{#1}\hspace{0.3em}}

\newcommand{\Description}[1]{}
\newcommand{\circled}[1]{\raisebox{.5pt}{\textcircled{\raisebox{-.9pt}{\scriptsize #1}}}}

\definecolor{deepblue}{RGB}{218,215,235}
\definecolor{lightblue}{RGB}{242,241,248}
\definecolor{bestgreen}{RGB}{217,242,217}
\newcommand{\best}[1]{\cellcolor{bestgreen}#1}
\DeclareRobustCommand{\bestlegend}{{\setlength{\fboxsep}{1.2pt}\colorbox{bestgreen}{Light-green cells}}}

\setlist{nosep,leftmargin=*}

\begin{document}

\date{}
\title{\Large \bf LegoMPS: Transparent Multi-Tenant GPU Sharing\\with CUDA-Error Isolation and Elastic Resource Reallocation}
\author{
{\rm Yongkang Zhang$^{1}$, Hongyi Lu$^{2,1}$, Fengwei Zhang$^{2}$, Xiaowen Chu$^{3,1}$, Shuai Wang$^{1}$}\\[0.5em]
{\normalsize $^{1}$The Hong Kong University of Science and Technology}\\
{\normalsize $^{2}$Southern University of Science and Technology (SUSTech)}\\
{\normalsize $^{3}$The Hong Kong University of Science and Technology (Guangzhou)}
}

\maketitle

\begin{abstract}
\input{sections/abstract/text}
\end{abstract}

\section{Introduction}\label{sec:intro}
\input{sections/introduction/text}

\section{Background and Motivation}\label{sec:background}
\input{sections/background/text}
\input{sections/motivation/text}

\section{LegoMPS Architecture Overview}\label{sec:legomps_overview}
\input{sections/architecture/text}

\section{Direct Queue Submission Without Proxies}\label{sec:direct-submission}
\input{sections/kernel_analyze/text}

\section{Single-Copy Shared Code and Module State}\label{sec:Context_Disaggregation}
\input{sections/driver-mmu/text}

\section{Containing Escaping GPU Faults}\label{sec:fault-sealing}
\input{sections/kernel_validation_and_transformation/text}

\section{Semantic Compatibility and Elastic Tier Routing}\label{sec:semantics-routing}
\input{sections/gpu_memory_management/text}

\section{Implementation}\label{sec:implementation}
\input{sections/implementation/text}

\section{Evaluation}\label{sec:evaluation}
\input{sections/evaluation/text}

\section{Discussion}\label{sec:discussion}
\input{sections/discussion/text}

\section{Related Work}\label{sec:related}
\input{sections/related-work/text}

\section{Conclusion}\label{sec:conclusion}
\input{sections/conclusion/text}
\label{LastBodyPage}

{\footnotesize
\bibliographystyle{plain}
\bibliography{references}}

\end{document}

%% file: sections/abstract/text.tex
Consolidating latency-sensitive (LS) inference alongside best-effort (BE) batch workloads on one GPU cuts infrastructure cost only if SM capacity adjusts to demand spikes within seconds and one tenant's CUDA faults never disrupt peers. Existing NVIDIA primitives force a binary trade-off: dynamic multiplexing places clients inside one shared failure domain, whereas spatial partitioning locks SM splits permanently.

This conflict arises because CUDA contexts couple resource ownership with execution fate. We present \textsc{LegoMPS}, a transparent GPU-sharing system built on \emph{split-context execution}: each application preserves a private non-MPS host context for buffers and handles, while kernels execute inside replaceable \emph{executor} contexts spanning pre-warmed SP-MPS tiers. Reallocating SMs becomes zero-copy user-space routing across tiers without GPU-kernel edits, needing at most a minimal ($<$10\,LOC) host SLO hook for burst-aware scheduling. To eliminate RPC overhead and per-tier code duplication, \textsc{LegoMPS} writes packets directly to exported executor queues, shares one globals heap beside a single read-only instruction buffer across tiers, and coordinates transitions via two-phase drains. To close escaping faults, \textsc{LegoMPS} applies load-time SASS sealing, separates DMA copy queues, extends \texttt{nvidia-uvm} across Open-Module GPUs, and pairs executors with raw-syscall guardians.

On A100, \textsc{LegoMPS} tracks native CUDA Graphs within 1\% and runs eager PyTorch at 0.91--1.01$\times$ native (versus 1.28--3.57$\times$ forwarding over legacy-cuDNN native, up to 5.71$\times$ default native), holding code memory flat across tiers. Untuned dynamic routing sustains 95.7--98.5\% burst SLO attainment, while live inference survives 18/18 faults and kills on each of A100, RTX~4500 Ada, and RTX~3090 with zero corrupted outputs.

%% file: sections/introduction/text.tex
Datacenter GPUs frequently sit partially idle despite high hardware costs: training pipelines stall on collective communication and storage I/O, while latency-sensitive (LS) inference clusters provision spare capacity for traffic spikes~\cite{Weng2022,Zhang2022a,Liu2024,Coppock2025}. Consolidating best-effort (BE) batch jobs alongside LS inference on a shared GPU reclaims those wasted cycles, provided two operational guarantees hold together~\cite{Robroek2024}: SM capacity must shift rapidly toward LS bursts, and software failures inside BE workloads must stay contained away from co-located LS services.

\begin{figure}[t]
    \centering
    \includegraphics[width=\columnwidth]{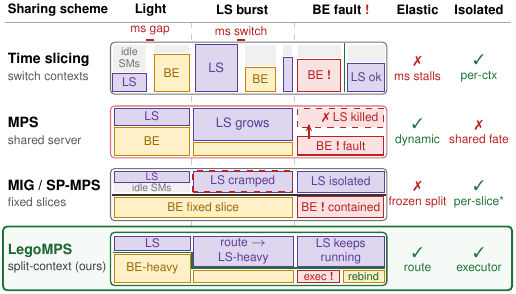}
    \caption{\textbf{GPU sharing schemes across elasticity and fault containment.} Context switching incurs millisecond stalls. MPS adjusts SMs fluidly yet collapses peers on one fatal error. MIG and SP-MPS isolate slices ($^*$unattributed traps still crash SP-MPS) while locking split ratios. \textsc{LegoMPS} supports both slice routing and software fault containment.}
    \label{fig:sharing-mechanisms}
\end{figure}

\PHM{The elasticity--isolation dilemma.} Existing NVIDIA multiplexing mechanisms force operators to sacrifice either responsiveness or safety (Fig.~\ref{fig:sharing-mechanisms}). Temporal context switching wastes milliseconds at every preemption~\cite{Bai2020,Bakita2024} and leaves SMs underutilized on small grids. Standard Multi-Process Service (MPS) achieves spatial elasticity, but a single context-fatal CUDA fault propagates across the shared server and kills healthy peers~\cite{nvidia-mps,Wu2020,Zhang2025c}. Conversely, hardware MIG and statically partitioned MPS (SP-MPS) enforce spatial slice isolation yet prohibit dynamic resizing~\cite{nvidia-mig,Li2022}: across A100 co-location runs, static SP-MPS splits forfeit 20--52\% throughput and raise LS p99 latency by up to $4.4\times$ (\S\ref{subsec:motivation}). User-space schedulers layered on top---TGS, Orion, Bullet, $\mu$Share, and LithOS---remain constrained by the underlying primitive~\cite{Wu2023,Foteini2024,Bullet2026,muShare2026,Coppock2025}, whereas PhoenixOS recovers state only after crashes occur~\cite{phoenixos2025}.

\PHM{Key insight.} The conflict persists because CUDA's context abstraction fuses resource ownership (allocations, loaded modules, and streams) with failure blast radius. \textsc{LegoMPS} breaks this coupling through \emph{split-context execution}: each application owns a non-MPS host context holding memory and handles, while kernels dispatch across disposable \emph{executor} contexts placed inside $K$ pre-warmed SP-MPS \emph{tiers} representing complementary LS/BE splits. Resizing SM shares reduces to user-space routing across resident tiers, tenant state survives executor failures, and isolation narrows to sealing faults that escape an SP-MPS slice (\S\ref{subsec:motivation}).

\PHM{Engineering hurdles.} Realizing split-context sharing introduces four challenges:
\begin{itemize}
  \item \textbf{C1 (Middleman latency):} Proxying CUDA calls over IPC~\cite{vCUDA2012,DBLP:conf/ccgrid/ReanoSD17,Cricket2021} incurs serialization, thread wakeups, and redundant driver round-trips on every kernel launch.
  \item \textbf{C2 (Multi-tier footprint):} Loading modules inside $K{+}1$ contexts replicates machine code (growing across $7.50$--$18.76$\,GiB unshared vs.\ a flat $3.78$--$3.81$\,GiB for $K{=}1$--$4$ shared) and splits static variables.
  \item \textbf{C3 (Partition escapes):} Experiments across A100, Blackwell RTX~5080, RTX~4500 Ada, and RTX~3090 (\S\ref{subsec:motivation}) expose faults that bypass native SP-MPS: unattributed traps, exiting-warp stores, smashed returns, copy-engine errors, and mid-kernel kills.
  \item \textbf{C4 (Transparency and smooth transitions):} Splitting client state from worker executors cannot break stream ordering, CUDA Graphs, or SM-count invariants while avoiding switch stalls and thrashing.
\end{itemize}

\PHM{Design summary.} \textsc{LegoMPS} addresses C1--C4 below the CUDA Driver API:
\begin{itemize}
  \item \textbf{Client-side queue submission (C1, \S\ref{sec:direct-submission}).} Executors export hardware compute and DMA rings at setup; clients patch pre-probed packet templates in user space without syscalls, IPC, or proxy threads.
  \item \textbf{Shared instruction and globals space (C2, \S\ref{sec:Context_Disaggregation}).} Executors load tiny metadata \emph{stubs}, while relocated machine code maps read-only once at identical VAs alongside a shared globals heap.
  \item \textbf{Load-time and runtime fault containment (C3, \S\ref{sec:fault-sealing}).} One static SASS pass appends exit-store barriers, bounds spilled returns, localizes hardware traps, and diverts unsealable kernels (1.5\% of 55.9K functions) to the client's private context. Dedicated DMA queues, Open-Module UVM extensions, and raw-syscall \emph{guardians} isolate copy, page-fault, and termination hazards.
  \item \textbf{Graph fidelity and SLO-driven routing (C4, \S\ref{sec:semantics-routing}).} Hardware-chained QMD graphs sustain native replay, two-phase drains eliminate transition time slicing, and a $<$10\,LOC SLO hook fixes occupancy misrouting and stale SM caching.
\end{itemize}

Built across $\sim$31K C++20 and 11K Rust lines (\S\ref{sec:implementation}), \textsc{LegoMPS} executes unmodified binaries under \texttt{LD\_PRELOAD} via utilization routing (\S\ref{subsec:tier-switch}) and adds the $<$10\,LOC SLO hook for burst adaptation (\S\ref{subsec:dynamic-colocation}). A100 Graph replay tracks native latency within 1\% with constant code footprint over $K{=}1$--$4$ tiers (\S\ref{subsec:runtime-overhead-e2}, \S\ref{subsec:costs-scope}). Dynamic routing hits 95.7--98.5\% SLO attainment across four BurstGPT scenarios untuned ($8.3$--$10.9{\times}$ \texttt{SP-MPS\,[26]} BE; $+47$--$92\%$ BE over static \texttt{LegoMPS\,[21]}; \S\ref{subsec:dynamic-colocation}), while LS inference survives 18/18 faults and kills on A100 (129/131 probes spare peers), 4500 Ada, and RTX~3090 with zero corrupted outputs (\S\ref{subsec:measured-fault-throughput}).

%% file: sections/background/text.tex
\subsection{GPU Hardware Submission and Sharing Primitives}\label{subsec:bg-submission}

\begin{figure}[t]
    \centering
    \includegraphics[width=\columnwidth]{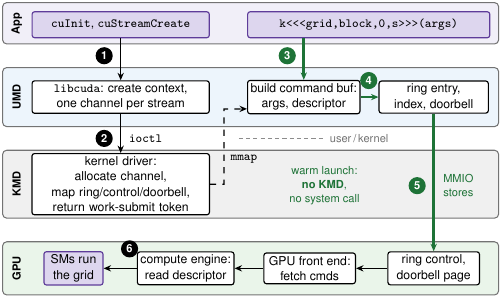}
    \caption{\textbf{Native CUDA GPU submission flow.} Stream initialization \circled{1}\circled{2} crosses into the KMD via \texttt{ioctl}s, whereas warm kernel launches \circled{3}--\circled{5} execute purely via user-space stores before hardware scheduling \circled{6}.}
    \label{fig:cuda-submission}
\end{figure}

To understand why cross-context kernel dispatch can bypass CPU proxies, we examine how CUDA submits work to NVIDIA hardware (Fig.~\ref{fig:cuda-submission}). Application processes manage resources through a \emph{context} encompassing virtual memory mappings, loaded modules, streams, and events~\cite{cuda-docs,Bakita2024}. At initialization, the user-mode driver (\texttt{libcuda}) opens the context and issues kernel-mode driver (KMD) \texttt{ioctl} requests \circled{1}\circled{2} to provision one hardware \emph{channel} per stream, receiving a channel submit token along with three user-mapped memory regions: a GPFIFO command ring, a ring control page tracking producer/consumer cursors, and a write-only doorbell aperture~\cite{nvidia-open-gpu-driver-610,nvidia-open-gpu-doc}.

Subsequent warm dispatches avoid kernel traps altogether. \texttt{libcuda} constructs a pushbuffer command stream \circled{3} carrying kernel arguments and a hardware \emph{launch descriptor} (QMD) specifying the instruction VA, grid/block geometry, shared-memory size, constant pointers, and a completion write target. Writing a GPFIFO entry, updating the producer cursor, and ringing the doorbell \circled{4}\circled{5} happen solely via user-space stores before the GPU host front end schedules the grid \circled{6}~\cite{YanKG26}.

\PHM{Comparing sharing primitives.} Default contexts share SMs via millisecond-scale time slicing~\cite{Bakita2024}. Standard MPS enables concurrent execution across clients with separate VAs under one daemon, but fatal faults propagate server-wide~\cite{nvidia-mps,Wu2020,Zhang2025c}. Hardware MIG partitions compute engines and DRAM channels rigidly; slice quantization and mandatory client drains rule out sub-minute resizing~\cite{nvidia-mig,Li2022}. Static-partitioned MPS (SP-MPS, flag \texttt{-S}) sits in between by binding each client to exclusive \emph{SM chunks} (such as 15 chunks on RTX~4500 Ada or 27 four-SM chunks on A100), unlike active-thread-percentage throttling that caps warp occupancy without containing errors~\cite{nvidia-mps,Bakita2023,Bakita2025}, yet SP-MPS freezes partition boundaries once clients connect. Finally, \texttt{libsmctrl}~\cite{Bakita2023} and CUDA Green Contexts (CUDA~12.4+)~\cite{cuda-docs} assign stream-level SM subsets inside one monolithic process/context, sacrificing binary transparency and cross-tenant fault boundaries.

%% file: sections/motivation/text.tex
\subsection{SP-MPS Limits: Partial Containment and Rigid Sizing}\label{subsec:motivation}

\begin{figure}[t]
    \centering
    \subfloat[Propagation scope]{\includegraphics[width=.33\columnwidth]{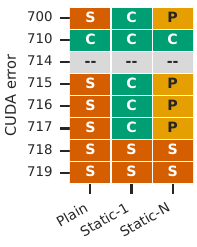}}\hfill
    \subfloat[Utilization, two timescales]{\includegraphics[width=.32\columnwidth]{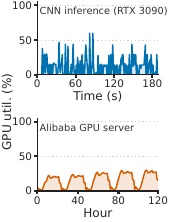}}\hfill
    \subfloat[SP-MPS vs plain MPS]{\includegraphics[width=.31\columnwidth]{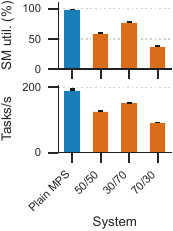}}
    \caption{\textbf{Limitations of native SP-MPS.} (a)~Fault blast radius (C/P/S: client, partition, server) on RTX~3090 (Static-1/N: peer outside/inside the injector's partition). (b)~1\,s NVML trace (top) alongside an hourly Alibaba PAI cluster log (bottom)~\cite{Li2026Alibaba}. (c)~Dynamic LS + BE co-location on A100: every static SP-MPS split forfeits SM utilization and throughput while inflating LS p99 by up to $4.4\times$.}
    \label{fig:motivation-context-tradeoff}
\end{figure}

\PHM{Blast radius of MPS and SP-MPS faults.} Within an MPS daemon, client contexts attach as subcontexts sharing a single driver channel group. Once a context-fatal CUDA error strikes, it invalidates the accepting context until either that context or the daemon restarts~\cite{cuda-runtime-types,Wu2020,Zhang2025c}, and driver teardown sweeps every channel in the group unless hardware localizes the faulting SM slice. Testing 22 fault-injection probes on an RTX~3090 (21 active cases; Fig.~\ref{fig:motivation-context-tradeoff}a) delineates this native boundary: SP-MPS confines illegal-instruction, invalid-space, misaligned-address, and illegal-address faults within the culprit's partition, whereas invalid program counters (PCs), program traps, and launch errors still bring down every peer sharing the server~\cite{cuda-runtime-types}.

\begin{figure}[t]
    \centering
    \includegraphics[width=\columnwidth]{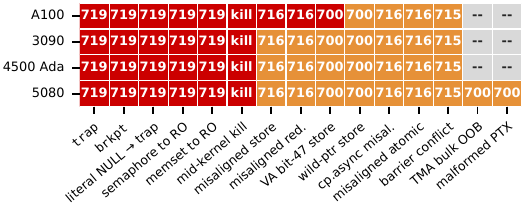}
    \caption{\textbf{Cross-generation SP-MPS containment matrix} (driver 610.43.02, three unanimous runs per cell). Labels show the injector's error code (\texttt{kill}: mid-kernel SIGKILL). Red: server-wide failure (S); orange: partition-contained (P, peer keeps running); ``--'': unsupported operation.}
    \label{fig:arch-isolation-matrix}
\end{figure}

\PHM{Hardware SM attribution governs fault containment.} Because GPU architectures vary in exception reporting precision, faults contained on one GPU frequently escape on another. Measuring fault-bearing PTX operations alongside a healthy peer under NVIDIA's official driver across A100, Blackwell RTX~5080, RTX~4500 Ada, and RTX~3090 exposes these architectural gaps (Fig.~\ref{fig:arch-isolation-matrix}). When hardware attaches SM coordinates---such as wild-pointer or unmapped global stores---SP-MPS isolates the crash on all three RTX GPUs. A100 exhibits a narrower boundary: misaligned stores, misaligned atomics/reductions, and out-of-range virtual stores issued by exiting warps drop SM attribution and trigger server-wide resets across 3/3 trials (both with and without FR-MPS). Trap instructions (including literal \texttt{NULL} writes compiled to traps) cause global error~719 on every GPU~\cite{nvidia-xid-msg,ptx-92-isa}. Read-only memsets, front-end semaphore releases outside SMs, and mid-kernel process kills also escape under the stock driver across all four GPUs, although enabling FR-MPS contains the semaphore escape on A100. Conflicting barriers wedge only their local slice, yet removing the hung tenant forces a full server restart.

\begin{table*}[t]
    \centering
    \caption{\textbf{Design comparison} across commodity GPU sharing and fault-isolation systems (\ding{51}: full support, $\triangle$: partial/conditional, \ding{55}: unsupported).}
    \label{tab:prior-work-capabilities}
    \scriptsize
    \setlength{\tabcolsep}{1.1pt}
    \renewcommand{\arraystretch}{0.90}
    \begin{tabular}{@{}l*{12}{c}@{}}
        \toprule
        & \multicolumn{8}{c}{\emph{Sharing and resource control}} & \multicolumn{3}{c}{\emph{Error isolation / recovery}} & \\
        \cmidrule(lr){2-9}\cmidrule(lr){10-12}
        \textbf{Capability} & \textbf{TGS}~\cite{Wu2023} & \textbf{Orion}~\cite{Foteini2024} & \textbf{MuxFlow}~\cite{Liu2024} & \textbf{Bullet}~\cite{Bullet2026} & \textbf{$\mu$Share}~\cite{muShare2026} & \textbf{SGDRC}~\cite{Zhang2025a} & \textbf{MIG}~\cite{nvidia-mig} & \textbf{LithOS}~\cite{Coppock2025} & \textbf{Guardian}~\cite{Pavlidakis2024a} & \textbf{PhOS}~\cite{phoenixos2025} & \textbf{FR-MPS}~\cite{DBLP:journals/corr/abs-2605-26461} & \textbf{LegoMPS} \\
        \midrule
        Dynamic SM isolation    & \ding{55} & \ding{55} & \ding{55} & $\triangle$ & \ding{55} & \ding{51} & \ding{55} & \ding{51} & $\triangle$ & \ding{55} & \ding{55} & \textbf{\ding{51}} \\
        CUDA-error isolation    & \ding{51} & \ding{55} & $\triangle$ & \ding{55} & \ding{55} & \ding{55} & \ding{51} & \ding{55} & $\triangle$ & $\triangle$ & $\triangle$ & \textbf{\ding{51}} \\
        CUDA Graph support      & \ding{55} & \ding{55} & \ding{55} & \ding{51} & \ding{55} & \ding{55} & \ding{51} & \ding{55} & \ding{55} & \ding{55} & \ding{55} & \textbf{\ding{51}} \\
        No kernel source needed & \ding{51} & \ding{51} & \ding{51} & \ding{51} & \ding{51} & \ding{55} & \ding{51} & \ding{51} & \ding{55} & \ding{51} & \ding{51} & \textbf{\ding{51}} \\
        \bottomrule
    \end{tabular}
\end{table*}

\PHM{Rigid partitions waste capacity during traffic bursts.} Datacenter GPU demand fluctuates across both hourly schedules~\cite{Li2026Alibaba} and sub-second inference bursts (Fig.~\ref{fig:motivation-context-tradeoff}b). Under A100 LS + BE co-location, static SP-MPS cuts SM occupancy (38--79\% vs.\ 98.8\% under plain MPS) and total throughput (48--80\%, Fig.~\ref{fig:motivation-context-tradeoff}c), inflating LS p99 by up to $4.4\times$ (33.2 to 146.8\,ms). Meanwhile, PhOS checkpoint/restore requires $>$6\,s on A100 (5.4--6.6\,s dump plus 0.4--0.7\,s restore, Table~\ref{tab:e3-recovery-detail}), making C/R purely post-crash and far too coarse for sub-second spikes. \textsc{LegoMPS} instead switches warm tiers without state copying (22\,ms median hold on ResNet-152, stretching to seconds behind long kernels, \S\ref{subsec:tier-switch}) and rebuilds failed tiers off-path.

\subsection{Separating Context State from Execution}\label{subsec:limitations-existing-works}

One structural flaw underlies both limits: CUDA binds state ownership and fault fate into one context. Holding ownership inside a non-MPS host context while dispatching kernels across disposable SP-MPS executors reduces SM scaling to user-space routing and shields handles, modules, streams, and graphs from worker crashes. Static and driver sealing (\S\ref{sec:fault-sealing}) then plug escaping faults across A100 and RTX GPUs.

Earlier designs inherit monolithic contexts (Table~\ref{tab:prior-work-capabilities}): schedulers throttle MPS, mask launches, reshape blocks, or patch drivers~\cite{Wu2023,Foteini2024,Liu2024,Bullet2026,Coppock2025,muShare2026,Zhang2025a}, API proxies disrupt captured Graphs~\cite{DBLP:conf/asplos/ChenCZXFC0SHC26}, C/R reacts post-mortem~\cite{Shukla2022,Yang2024,phoenixos2025,Pavlidakis2024a}, and FR-MPS catches only UVM page faults.

\PHM{Threat model.} Unmodified co-tenants may emit malformed arguments, load flawed cubins, trigger fatal GPU exceptions, or crash mid-kernel~\cite{Lee2022,Pavlidakis2024a}. \textsc{LegoMPS} isolates GPU-code and exit failures, assuming the host OS, driver, daemons, and \textsc{LegoMPS} runtime (with our \texttt{nvidia-uvm} patch) are trusted; orthogonal intra-process sandboxes protect writable host rings (\S\ref{sec:discussion})~\cite{DBLP:conf/uss/Vahldiek-Oberwagner19,Hedayati2019Hodor}. Hardware failures (ECC/PCIe resets) and cache/DRAM timing channels lie out of scope~\cite{Wu2017,Zhang2023,Zhang2024}, though operators may nest \textsc{LegoMPS} inside outer MIG partitions~\cite{nvidia-mig}.

%% file: sections/architecture/text.tex
\begin{figure}[t]
    \centering
    \includegraphics[width=\columnwidth]{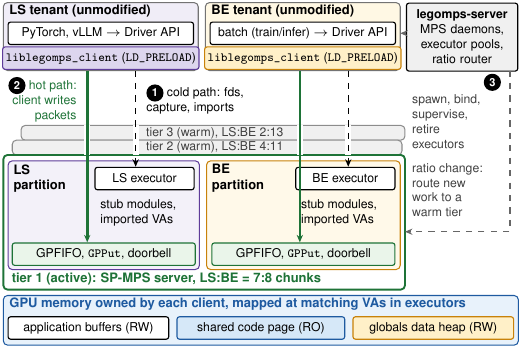}
    \caption{\textbf{\textsc{LegoMPS} overview} on a 15-chunk GPU (e.g., 4500 Ada). Tenant host contexts hold memory and handles outside MPS, while sealed kernels run inside per-tier executors. \circled{1}~Cold setup: queue export and witness probing. \circled{2}~Hot path: client-side packet writes. \circled{3}~Control plane: pool supervision and tier routing.}
    \label{fig:legomps-arch}
\end{figure}

\textsc{LegoMPS} splits each CUDA context across three runtime roles (Fig.~\ref{fig:legomps-arch}). An \texttt{LD\_PRELOAD} library (\texttt{liblegomps\_client}) interposes below PyTorch and cuBLAS inside unmodified tenant binaries. Per-partition workers (\texttt{legomps\_executor}) host isolated execution contexts inside SP-MPS slices, while a node-wide manager (\texttt{legomps-server}) coordinates MPS daemons, warm worker pools, and tier switching.

\PHM{Guiding principles.} \textsc{LegoMPS} follows three architectural tenets:
\begin{itemize}
  \item \textbf{Non-intrusive integration.} PyTorch, vLLM, and CUDA Graph pipelines run unchanged under \texttt{LD\_PRELOAD}; completely unmodified apps leverage utilization routing, whereas burst-aware SLO routing uses $<$10\,LOC inside the LS loop (\S\ref{subsec:tier-switch}), rejecting unsupported APIs explicitly.
  \item \textbf{Architecture independence.} Rather than baking in fragile driver offsets or chip-specific descriptors, \textsc{LegoMPS} learns launch packets via differential probing over metadata stubs (\S\ref{subsec:packet-program}) and isolates ISA sealing in one static pass (\S\ref{subsec:sass-sealing}), porting cleanly across A100, RTX~3090, and 4500 Ada.
  \item \textbf{Zero-copy elasticity.} Pre-warmed tiers, shared read-only code, and lock-free user-space patching avoid forwarding IPC, kernel-launch syscalls, and checkpoint/restore.
\end{itemize}

\PHM{Why build tiers on SP-MPS rather than MIG.} Hardware MIG programs compute slices and memory controllers globally, limiting a GPU to one static layout at a time until every client drains and instances rebuild~\cite{nvidia-mig,Li2022}. By contrast, SP-MPS enforces TPC masks per server subcontext~\cite{nvidia-mps,Bakita2023,Bakita2025}, permitting multiple SP-MPS daemons to run side-by-side on one device~\cite{nvidia-mps,Bakita2024} and maintain distinct SM ratios concurrently.

\PHM{Tier topology.} Per device, \texttt{legomps-server} maintains $K$ concurrent SP-MPS daemons (\emph{tiers}) labeled by LS quota \texttt{[$r$]}: across A100's 27 chunks, \texttt{[8]} pairs 8 LS with 19 BE chunks, while \texttt{[8,14,21,26]} covers 30--96\% of LS capacity. Each admitted client attaches to $K$ warm executors (one per tier), though only the \emph{active} tier executes kernels. Restricting co-location to two roles (LS + BE) keeps splits one-dimensional without $R{\cdot}K$ context growth.

\PHM{Client-held state vs.\ worker execution.} Keeping \texttt{liblegomps\_client} out of MPS places its native context outside any server failure group, where it loads metadata \emph{stubs} (\S\ref{sec:Context_Disaggregation}), serves API queries, and owns buffers and streams. Device allocations use 2\,MiB fd-shareable CUDA VMM blocks mapped at identical VAs in every executor while enforcing role-specific memory reservations and free-memory queries; pinned host memory and completion flags reside in shared \texttt{memfd} pages.

\PHM{Cold setup vs.\ hot dispatch.} Infrequent control operations (module loads, allocations, stream setup, first-time launches) broadcast to all $K$ executors across a \texttt{futex} ring (\circled{1} in Fig.~\ref{fig:legomps-arch}). Hot operations---launches, transfers, memsets, events, and Graphs---bypass workers completely: clients emit packets directly onto the active tier's compute or DMA queue (\circled{2}, \S\ref{sec:direct-submission}--\S\ref{sec:semantics-routing}) without IPC, while \texttt{legomps-server} rebalances SMs purely by routing (\circled{3}).

%% file: sections/kernel_analyze/text.tex
\subsection{Bypassing CPU-Side API Proxies}\label{subsec:why-not-forward}

\begin{figure*}[t]
    \centering
    \includegraphics[width=\textwidth]{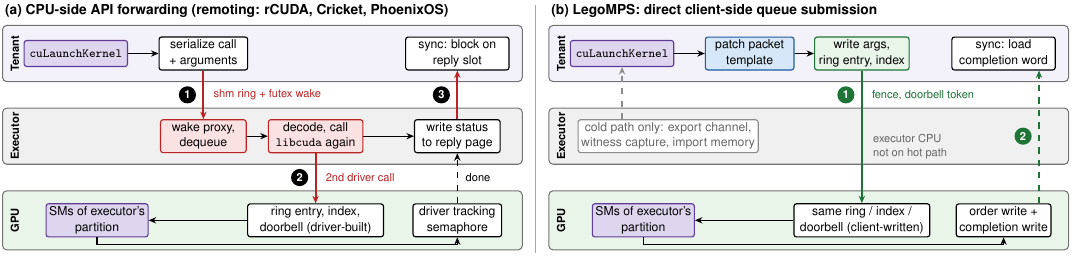}
    \caption{\textbf{Comparing cross-context dispatch.} (a)~API remoting adds shared-memory IPC, worker wakeups, and redundant driver invocations on every launch \circled{1}\circled{2}, plus a response wait at sync \circled{3}. (b)~\textsc{LegoMPS} exports hardware rings once (dashed); clients patch verified templates locally \circled{1} and read GPU-written completion words~\mbox{\circled{2}}.}
    \label{fig:forwarding-vs-direct}
\end{figure*}

Executing kernels inside a separate worker context (Challenge~C1) via traditional API forwarding~\cite{vCUDA2012,DBLP:conf/ccgrid/ReanoSD17,Cricket2021,phoenixos2025} (Fig.~\ref{fig:forwarding-vs-direct}a) requires copying call metadata onto a shared buffer \circled{1}, signaling a proxy thread to re-invoke \texttt{libcuda} \circled{2}, and waiting for a completion response \circled{3}. Every launch therefore incurs duplicate descriptor encoding plus cross-process wakeups. Benchmarking an early forwarding design revealed 2.7\,$\mu$s per \texttt{futex} round trip, inflating a 112\,$\mu$s eager PyTorch iteration to 160\,$\mu$s. Because warm CUDA submissions are already pure user-space writes (\S\ref{subsec:bg-submission}), \textsc{LegoMPS} removes the proxy CPU entirely: executors export their hardware rings during setup so clients can write packets straight into the GPU queues (Fig.~\ref{fig:forwarding-vs-direct}b).

\subsection{Exporting Queues Across Processes}\label{subsec:channel-export}

\PHM{Runtime channel discovery.} Rather than hard-coding internal driver offsets, \textsc{LegoMPS} identifies hardware queues dynamically at stream creation. When an application first touches a stream, each executor allocates a native stream while intercepting setup calls and \texttt{mmap} regions to uncover the GPFIFO ring, producer pointer, and doorbell aperture. Since NVIDIA packs channels into shared buffers and defers doorbell updates, \textsc{LegoMPS} flushes buffered state with a warm-up launch, observes which ring offset advances, and verifies the doorbell token via two consecutive completion checks across quiet windows. Duplicated device descriptors and descriptor/completion \texttt{memfd} pages then transfer over a Unix socket for both compute and DMA copy streams.

\subsection{Differential Template Probing}\label{subsec:packet-program}

\PHM{Extracting architecture-independent templates.} Because pushbuffer and QMD formats evolve across GPU generations, \textsc{LegoMPS} infers launch templates black-box during setup (\S\ref{subsec:ring-ownership}). First, a header walker parses self-describing commands in NVIDIA's open interface (ID and word length) to separate argument writes, pointers, and descriptors without hard-coded offsets. Each executor then submits a kernel's immediate-exit \emph{stub} (\S\ref{sec:Context_Disaggregation}) under single-field perturbations---grid, block, shared memory, parameters, code VA, constant banks, and completion pointer. Bytewise diffs isolate field offsets and masks while discarding recycled counters, yielding a portable \emph{packet template} storing baseline payload bytes and \texttt{(offset, width, shift, mask, source)} patch rules. All $K$ partitions must match across witnesses so tier shifts skip re-probing. This pipeline covers distinct QMD chips (A100, RTX~3090, 4500 Ada) and DMA transfers, keeping dispatch (\S\ref{subsec:hot-path}) hardware-neutral.

\PHM{Channel-local ordering without neighbor stalls.} Direct submission prevents two races. First, stripping private driver writes avoids corrupting driver tracking state. Second, hardware front ends can fetch descriptors \emph{past} advancing consumer indices, so early slot reuse corrupts launches, yet a global wait-for-idle stalls siblings~\cite{nvidia-open-gpu-doc} (spiking 4500 Ada co-tenant launch latency from 5.4\,$\mu$s to 11\,ms at depth~64). Assigning private payload/descriptor buffers per stream plus a three-step \emph{channel-local fence}---a tail barrier ordering arguments, a per-channel acquire blocking only that stream until the predecessor finishes, and a host-notifying release---keeps neighbor launches native (5.1--5.5\,$\mu$s) and dependent chains at 8.00 vs.\ 8.06\,$\mu$s native.

\subsection{User-Space Hot Path}\label{subsec:hot-path}

Post-warmup, \texttt{cuLaunchKernel} runs four user-space steps: resolve channel and template; wait on a recycled slot's completion word if wrapping while patching args; take a per-channel CAS spinlock checking cursors and worker liveness (\S\ref{subsec:ring-ownership}); and append the GPFIFO slot, update the producer cursor, and write the doorbell under fences. Avoiding driver locks, tracking, deferred cleanups, and MMIO polling against NUMA-local memory edges out native launch latency (\S\ref{subsec:runtime-overhead-e2}). BE jobs optionally offload writes to a flusher thread (\emph{batch} mode).

\subsection{Shared Ring Ownership with the Driver}\label{subsec:ring-ownership}

Setup operations still invoke the native driver inside executors, leaving its cached producer cursor behind client submissions. Anchoring the true cursor in shared memory, \textsc{LegoMPS} guards native calls inside a \emph{synchronized driver window}: each executor acquires the channel lock, waits for completions up to the shared cursor, pads no-ops to match the driver's internal index, rings the doorbell, runs the native call, and absorbs any driver cursor advance back into shared memory (verified across $4{\times}10^4$ interleaved windows without cursor drift).

%% file: sections/driver-mmu/text.tex
\begin{figure*}[t]
    \centering
    \includegraphics[width=\textwidth]{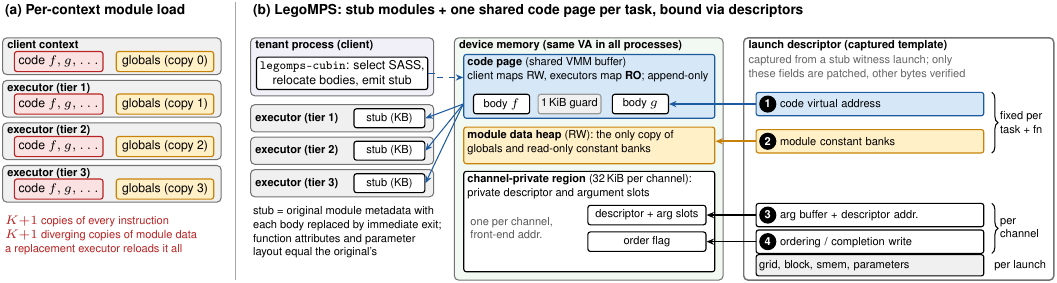}
    \caption{\textbf{Single-copy code sharing across tiers.} (a)~Per-context loading replicates code and globals $K{+}1$ times. (b)~\textsc{LegoMPS} loads metadata stubs natively, maps relocated SASS once RO at matching VAs, centralizes globals in one heap, and binds descriptors: \circled{1}~code VA, \circled{2}~constant banks, \circled{3}~channel argument/descriptor slots, and \mbox{\circled{4}}~ordering write.}
    \label{fig:code-page-qmd}
\end{figure*}

Direct queue writes eliminate RPC hops across $K$ executors, yet loading modules inside $K{+}1$ contexts poses Challenge~C2: independent per-context loading (Fig.~\ref{fig:code-page-qmd}a) multiplies device code $K{+}1$-fold (reaching $7.50$--$18.76$\,GiB vs.\ $3.78$--$3.81$\,GiB when shared, Fig.~\ref{fig:legomps-ablation}c, \S\ref{subsec:costs-scope}), fragments module state, and forces full reloads after worker failures. Controlling each descriptor's instruction address (\S\ref{subsec:packet-program}) lets all tiers execute from one shared buffer (Fig.~\ref{fig:code-page-qmd}b).

\subsection{Metadata Stub Synthesis}\label{subsec:shell}

On \texttt{cuModuleLoad*}, \textsc{LegoMPS} unpacks cubin/fatbinary objects (JIT-linking PTX first) and reads ELF sections to extract raw SASS before relocation and sealing. To avoid replicating code across tiers, \texttt{legomps-cubin} produces a \emph{stub} retaining ELF metadata, symbols, parameters, and constants while replacing every body with immediate exit. Loading stubs keeps stack queries and probing exact: metadata matches across 5,080 parameters in 2,656 Ampere/Ada functions, and masked witnesses differ only in instruction and constant pointers.

\subsection{Shared Read-Only Code Buffer}\label{subsec:code-page}

GPU instruction fetches read normal device allocations lacking execute-disable flags~\cite{Guo2024}. \textsc{LegoMPS} maps a 64\,GiB VA slice backed by 2\,MiB VMM chunks---the shared \emph{code page}---writable only in the client and read-only at identical VAs across workers. At first kernel or graph instantiation, the host relocates the reachable call graph once onto this page. Four invariants prevent I-cache flushes: client-only writes (R1), monotonic VAs without reuse (R2), upload before QMD binding (R3), and 1\,KiB inter-body guards (R4, zero stale fetches in $10^5$ trials). Tested kernels---82 BE and 71 LS across NCCL, vLLM~\cite{Kwon2023}, Triton~\cite{DBLP:conf/pldi/TilletKC19}, and PyTorch~\cite{Paszke2019}---relocate cleanly, while static sealing (\S\ref{subsec:sass-sealing}) clears 98.5\% of 55,852 audited Ampere functions without missing fallbacks (Table~\ref{tab:sass-corpus-audit}).

\PHM{Helper trampolines.} Unresolved driver symbols (e.g., assertions, \texttt{printf}) resolve to distinct addresses across executors; executing callers in the client context disables Graphs and slows PyTorch/vLLM by 41--567$\times$. Each executor instead maps RO jump trampolines targeting its helpers at one common VA, merging per-worker helper slots into a private constant view during probing.

\subsection{Globals Heap, VMM, and Descriptor Binding}\label{subsec:qmd-binding}

Device globals and constants live once inside a shared RW \emph{globals data heap} at matching VAs; explicit allocations and PyTorch pools likewise export 2\,MiB shareable VMM blocks across $K$ tiers, replaying tier permissions on rebuilds and deferring frees until streams drain. Probing fixes four descriptor targets (Fig.~\ref{fig:code-page-qmd}b): code VA \circled{1}, constant banks \circled{2}, channel slots \circled{3}, and order counter \circled{4}, letting rebuilt workers rebind without recopying state.

%% file: sections/kernel_validation_and_transformation/text.tex
\subsection{Static Binary Sealing and DMA Queue Separation}\label{subsec:sass-sealing}

While client-owned memory (\S\ref{sec:legomps_overview}) and shared RO code (\S\ref{sec:Context_Disaggregation}) outlive crashing workers, SP-MPS escape vectors (Challenge~C3, Fig.~\ref{fig:arch-isolation-matrix}) could otherwise bring down an MPS daemon. \textsc{LegoMPS} seals these gaps across five coordinated defenses: client-side allocations, SP-MPS spatial slices, SASS binary sealing with dedicated copy engines, Open-Module UVM fixes, and OS guardians (\S\ref{subsec:uvm-guardians}).

\PHM{Load-time SASS sealing.} Skipping heavyweight dynamic instrumentation~\cite{DBLP:conf/micro/VillaSNK19}, \texttt{legomps-cubin} statically analyzes reachable call graphs per loaded module and injects three protections (Table~\ref{tab:sass-corpus-audit}):
(i)~\emph{Store drainage at exits.} On Volta--Ada cubins, predicated exits redirect to a compact epilogue carrying a memory-error barrier prior to terminating, preserving relative offsets while fencing pending global writes to the faulty SM.
(ii)~\emph{Return bounds and trap trapping.} Indirect stack returns~\cite{Guo2024} vector through an appended checker enforcing target alignment and call-closure membership, stopping misaligned-PC server resets (error~718). Out-of-range returns and explicit trap instructions redirect into a pre-barrier fault handler, converting daemon-wide trap halts (719) and zero-padding fall-throughs into local illegal-instruction exceptions (715).
(iii)~\emph{Local client fallback.} Kernels using unverified indirect jumps, device-side allocation launches, unbounded recursion, or unpatched traps run privately in the tenant's unshared client context away from peers; texture/surface instructions and unvalidated switch tables similarly map to private fallback (unimplemented today, Table~\ref{tab:sass-corpus-audit}), while infinite loops drain via guardians.

\PHM{Isolated DMA engines.} Host--device transfers run over per-executor copy channels using dedicated DMA engines rather than the shared compute front end, restricting bad host/device addresses to the misbehaving process. Device-to-device copies and fills run as sealed compute kernels terminated by a store barrier.

\subsection{UVM Extensions, Guardians, and Async Failover}\label{subsec:uvm-guardians}

\PHM{Hardening Open-Module UVM.} Prior FR-MPS~\cite{DBLP:journals/corr/abs-2605-26461} alters \texttt{nvidia-uvm} so MMU faults zero-fill a dummy page and tear down the offender's mapping. Inside shared Open-Module code supporting Ampere, Ada, and Blackwell, \textsc{LegoMPS} contributes three extensions:
(i)~\emph{Latching fault status:} records error~700 in an executor page \emph{prior to} dummy remapping, preventing false success returns;
(ii)~\emph{Code-page preservation:} writes to shared RO instructions cause FR-MPS to wipe the full 2\,MiB region and break all tenants---instead, \textsc{LegoMPS} retains backing physical frames on map, DMA-copies intact pages into a fresh backing block, and atomically flips PTEs; and
(iii)~\emph{Deferring preemption:} disables forced preemption past 64 faults so teardown waits for guardians.

\PHM{OS guardians and deferred cleanup.} Abrupt exits ordinarily tear down driver FDs and MPS. Every executor spawns a lock-free raw-syscall \emph{guardian} thread sharing its VM and descriptor table (immune to \texttt{SIGKILL}), holding FDs open until channels quiesce. On faulted exit, \texttt{legomps-server} invokes \emph{deferred drain}: poisoned guardians park off-path until healthy peers finish using that slice, while clean exits close silently without restarting MPS.

\PHM{Fast detection and off-path rebuild.} \texttt{pidfd} events catch dead workers alongside 250\,$\mu$s flag polling (100\,$\mu$s during faults), decoupled from 100\,ms routing (\S\ref{subsec:tier-switch}), propagating fatal faults over dummy replays so broken tasks exit cleanly. Multi-tier LS hops between requests without pausing active inference while degraded slices rebuild off-path under a $\le 5$\,s teardown guard (2.3--6.5\,s, Table~\ref{tab:e3-recovery-detail}); queued arrivals block briefly on rebuild, whereas single-tier LS runs alongside a parked BE guardian until BE exits.

\PHM{End-to-end trace.} If a BE kernel on \texttt{[14]} corrupts a stack return, the guard clamps to a slice-local trap, BE reads error~715 at sync, LS keeps issuing, BE's guardian parks until LS drains \texttt{[14]}, and \texttt{legomps-server} rebuilds the poisoned tier off-path.

%% file: sections/gpu_memory_management/text.tex
\subsection{Preserving CUDA Semantics Across Tiers}\label{subsec:cuda-semantics}

To solve Challenge~C4, \textsc{LegoMPS} retains standard CUDA return codes, stream ordering, and Graph behavior during tier switches, checked by differential testing against native execution.

\PHM{Streams, events, copies, and faults.} Each stream tracks monotonic issued, published, and GPU-completed sequence counters; synchronization flushes buffered batches and spins until hardware completion reaches the tail. Events log \texttt{(channel, sequence)} tokens plus timestamps, inter-stream waits emit GPU acquires solely for unfinished work, and legacy/default stream rules match CUDA semantics. Dedicated DMA copy channels serve H2D/D2H transfers over per-channel acquires backed by 16\,MiB staging buffers or pinned \texttt{memfd}s, while compute queues execute D2D transfers and memsets (\S\ref{subsec:sass-sealing}). Parameter validation runs synchronously in stubs; GPU exceptions surface asynchronously at sync.

\PHM{CUDA Graphs.} Graph capture~\cite{cuda-programming-guide} stays native inside the client process while logging node metadata such as dynamic shared-memory size. Compute and D2D subgraphs compile into hardware-chained QMD blocks inside a 4\,GiB VMM pool, while DMA steps target copy queues. Double-buffered launch replay modifies only two fields---the root invalidation word and tail counter---bypassing per-node driver overhead~\cite{nvidia-open-gpu-doc} through prefetching, chaining, and $O(1)$ slot updates. At 800 nodes, per-node overhead drops from 0.70 to 0.58\,$\mu$s on 4500 Ada and from 1.11 to 0.95\,$\mu$s on A100 (Table~\ref{tab:e2-overhead-detail}).

\subsection{Elastic Tier Routing}\label{subsec:tier-switch}

\PHM{Latency histograms over occupancy alone.} Without disturbing application threads, \texttt{legomps-server} samples queue backlogs and latency buckets every 100\,ms. Binary-only clients rely on utilization triggers, yet raw SM utilization misjudges tail SLO margins: decode kernels saturate SMs despite comfortable headroom (starving BE), whereas sub-millisecond DLRM-I looks lightly utilized even while breaching 1.5\,ms. Adding a lock-free $<$10\,LOC LS loop annotation populates a 40-bucket histogram consumed by a Heracles-style~\cite{Lo2015Heracles} policy: it scales up when p95 tops $1.0\times$ SLO and scales down when BE has queued demand while the narrower partition absorbs arrival rate or sustains p95 $\ll 1.0\times$. Reporting role-maximum SMs during initialization stops PyTorch and cuDNN from sizing kernels for a small starting partition, avoiding a 40\% DLRM-I regression (Table~\ref{tab:sm-count}).

\PHM{Non-overlapping tier drains.} Because thread blocks run to completion~\cite{Wu2017,Bakita2024} beside unsliced BE work, moving LS early triggers time slicing across servers. A pause flag stalls new BE kernels as LS advances, polling BE every 1\,ms ($\le$3\,s cap to prevent LS starvation) before updating the tier epoch and rebinding streams without re-probing. Along 4-tier \texttt{[8,14,21,26]} traces (\S\ref{subsec:eval-methodology}), drain holds measure 22/98\,ms (p50/p95 across 14 transitions) on R152-I+PPO, 68/973\,ms (20 shifts) on R50+VGG-19, and 43\,ms median / 131\,ms max (11 shifts) on vLLM.

\PHM{Idle borrowing.} An optional mode grants BE the whole GPU once LS sits idle for 80\,ms, backing off exponentially after short grants. Borrowed BE runs inside a private non-MPS context to isolate LS, slicing heavy kernels into 500\,$\mu$s LithOS-like pieces~\cite{Coppock2025} and caching subgraphs ($\le 2$ active chunks). Upon LS arrival, an atomic revoke flag drains inflight BE slices in 6--24\,ms.

%% file: sections/implementation/text.tex
Our \textsc{LegoMPS} prototype spans $\sim$31K LOC of C++20---covering the \texttt{LD\_PRELOAD} client, worker executors, syscall guardians, user-space ring engine, and shared headers---paired with $\sim$11K LOC of Rust across \texttt{legomps-server}, \texttt{legomps-cubin}, and \texttt{legompsctl}, coordinated via shared memory on Linux NVIDIA driver \texttt{610.43.02}. Automated differential probing absorbs minor driver version changes, while versioned ABI checks gate unsupported setups at admission. Mapping GPU channel rings, doorbells, and QMD layouts across A100, RTX~3090, and 4500 Ada required roughly a week with automated witness scripts. Driver-side fault extensions build on FR-MPS~\cite{DBLP:journals/corr/abs-2605-26461} via three concise patches inside Open-Module \texttt{nvidia-uvm}.

%% file: sections/evaluation/text.tex
We examine four central questions:
\begin{itemize}[leftmargin=*,nosep,topsep=2pt]
  \item \textbf{RQ1:} What SLO attainment and BE throughput does untuned routing deliver alongside Graphs, two-phase drains, and SM-count reporting (C4, \S\ref{subsec:dynamic-colocation})?
  \item \textbf{RQ2:} How closely do direct rings and chained Graphs match native CUDA versus async RPC proxies (C1, \S\ref{subsec:runtime-overhead-e2})?
  \item \textbf{RQ3:} How effectively does \textsc{LegoMPS} isolate faults and crashes across GPUs, and how fast are off-path rebuilds vs.\ C/R (C3, \S\ref{subsec:measured-fault-throughput})?
  \item \textbf{RQ4:} What initialization latency, GPU memory usage, and SASS sealing coverage emerge across $K$ tiers (C2, \S\ref{subsec:costs-scope})?
\end{itemize}

\begin{figure*}[t]
    \centering
    \includegraphics[width=\textwidth]{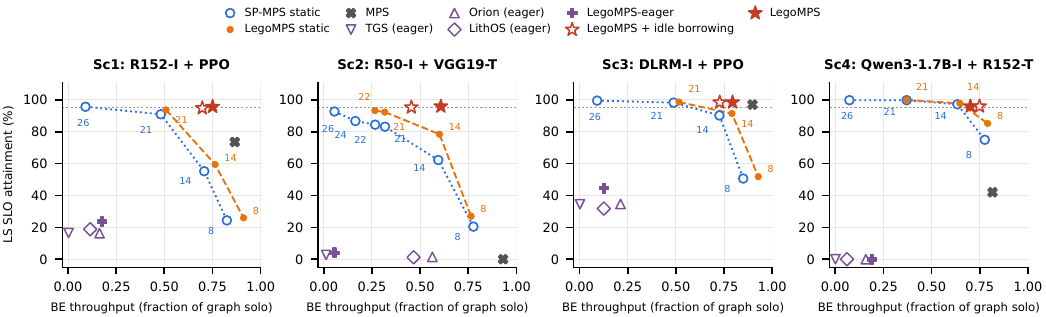}
    \caption{\textbf{BurstGPT trace colocation across Sc1--Sc4 (\S\ref{subsec:eval-methodology}) on A100 80\,GiB} (BE relative to solo Graph throughput). Targets: Sc1 25\,ms, Sc2 5.5\,ms, Sc3 1.5\,ms, Sc4 TTFT$\le$250\,ms and TPOT$\le$16\,ms (first/per-token latency). Grey line: 95\% attainment. Dotted/dashed curves connect static splits; open \texttt{LegoMPS + idle borrowing} gives up $0.05$--$0.15$ BE in Sc1--Sc3 (94.8--98.4\% attainment) and lifts BE $+0.05$ at 95.9\% in Sc4. Eager arms omit Graphs.}
    \label{fig:dynamic-frontier}
\end{figure*}

\subsection{Experimental Setup}\label{subsec:eval-methodology}

\PHM{Platform and workloads.} All main experiments run on PCIe A100 80\,GiB GPUs (\texttt{sm\_80}, CUDA~12.4, driver~610.43.02), chosen because A100 SP-MPS exposes the broadest set of escaping faults (Fig.~\ref{fig:arch-isolation-matrix}; 4500 Ada and RTX~3090 appear in \S\ref{subsec:measured-fault-throughput}). Matching LithOS~\cite{Coppock2025}, four LS-inference + closed-loop BE-training pairs span vision, recommender, and LLM models:
\textbf{Sc1} pairs FP32 ResNet-152~\cite{He2016} (R152-I, $512{\times}512$, 126\,req/s peak, 25\,ms SLO) with PPO~\cite{Schulman2017} RL (1024/256);
\textbf{Sc2} pairs FP16 ResNet-50 (R50, $224{\times}224$, batch~4, 540\,req/s peak, 5.5\,ms SLO) with BF16 VGG-19~\cite{DBLP:journals/corr/SimonyanZ14a} (batch~64);
\textbf{Sc3} pairs DLRM-I~\cite{DBLP:journals/corr/abs-1906-00091} (1.5\,ms SLO, 1,350\,req/s peak) with PPO; and
\textbf{Sc4} pairs R152-T with vLLM~\cite{Kwon2023} Qwen3-1.7B-I~\cite{DBLP:journals/corr/abs-2505-09388} ($\le$32 sequences, 226/195 in/out tokens, 11.2\,req/s peak, TTFT$\le$250\,ms, TPOT$\le$16\,ms).
Following prior work~\cite{Han2022,Wu2023,Ng2023,Foteini2024,Zhao2025Tally,Coppock2025}, SLOs equal 4.0--4.4$\times$ solo p50 (TTFT/TPOT bounds for vLLM). Because cluster datasets like Alibaba~\cite{Li2026Alibaba} report coarse minute/hour totals, Sc1--Sc4 replay second-level BurstGPT spikes~\cite{Wang2025BurstGPT}, supplemented by staircase ablations.

\PHM{Baselines.} We evaluate dynamic \texttt{LegoMPS} (\texttt{[8,14,21,26]}, with optional idle borrowing) and static \texttt{LegoMPS} against plain MPS, fixed SP-MPS tiers (\texttt{[8]/[14]/[21]/[26]}), Orion~\cite{Foteini2024}, TGS~\cite{Wu2023}, and LithOS~\cite{Coppock2025}. TGS and Orion use upstream code; for closed-source LithOS, our tuned re-implementation captures all paper mechanisms (QMD preludes, atomization, right-sizing, shared-memory state). Because those three omit CUDA Graphs, Graph-SLO comparisons run them eagerly against \texttt{LegoMPS-eager}. Unmodified binaries run static \texttt{LegoMPS}, while SLO routing inserts the $<$10\,LOC LS loop annotation. MIG (no sub-minute resizing, \S\ref{subsec:limitations-existing-works}), Green Contexts~\cite{cuda-docs} (single-process SM pinning), and Bullet~\cite{Bullet2026} (LLM-specific) lie outside scope.

\subsection{Burst Colocation and Ablation Study}\label{subsec:dynamic-colocation}

\begin{figure*}[t]
    \centering
    \includegraphics[width=\textwidth]{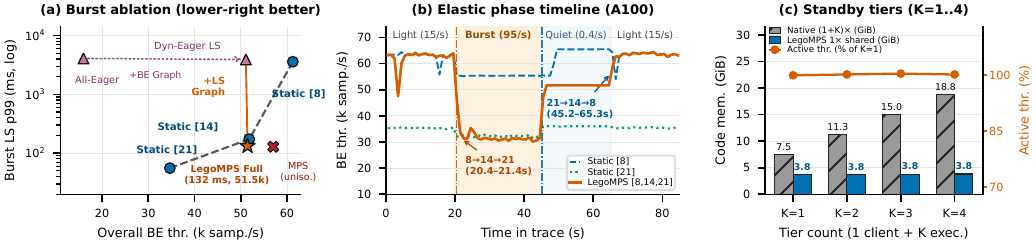}
    \caption{\textbf{A100 80\,GiB mechanism ablation} (median of three runs, utilization policy without latency hooks). (a)~85\,s R152-I + PPO burst (\texttt{15$\to$95$\to$0.4$\to$15\,req/s}). (b)~BE throughput and tier switches ($8{\to}14{\to}21$, $21{\to}14{\to}8$). (c)~$K{=}1$--$4$ tiers: shared code memory vs.\ $(1{+}K){\times}$ native copies (90 modules, 5,760 kernels) and R152-I throughput vs.\ $K{=}1$.}
    \label{fig:legomps-ablation}
\end{figure*}

\begin{table}[t]
    \centering
    \caption{DLRM-I SM-count ablation (400\,req/s over 40\,s, and 200\,req/s on 8 chunks, PPO BE, 21 chunks unless noted). \emph{Service}, \emph{End-to-end}, \emph{BE iteration}: kernel service, end-to-end latency, and PPO step duration. \bestlegend\ denote best.}
    \label{tab:sm-count}
    \scriptsize
    \setlength{\tabcolsep}{1.8pt}
    \renewcommand{\arraystretch}{0.86}
    \begin{tabular}{@{}lrrr@{}}
        \toprule
        Topology and history (reported SMs) & Service p50 & End-to-end p99 & BE iteration \\
        \midrule
        Single tier [21] (84) & \best{0.43\,ms} & \best{1.08\,ms} & \best{29.0\,ms} \\
        {[8,14,21]}, start 21, no switch (84) & \best{0.43\,ms} & 1.09\,ms & 29.8\,ms \\
        {[8,14,21]}, 8$\to$14$\to$21, active (32) & 0.61\,ms & 1.74\,ms & 29.8\,ms \\
        \quad + old-tier channels destroyed after 3\,s & 0.61\,ms & 1.73\,ms & 29.7\,ms \\
        {[8,14,21]}, 8$\to$14$\to$21, largest (84) & 0.44\,ms & 1.11\,ms & 29.6\,ms \\
        \midrule
        On 8 chunks, active tier (32) & 0.84\,ms & 1.98\,ms & \best{15.9\,ms} \\
        On 8 chunks, largest partition (84) & \best{0.77\,ms} & \best{1.77\,ms} & \best{15.9\,ms} \\
        \bottomrule
    \end{tabular}
\end{table}

\PHM{Untuned dynamic routing meets burst SLOs (Fig.~\ref{fig:dynamic-frontier}).} With zero workload-specific tuning, \texttt{LegoMPS\,[8,14,21,26]} delivers 95.7--98.5\% SLO attainment across Sc1--Sc4, whereas no practical fixed partition reaches 95\% throughout. Static allocations that hold 95\% when peaks stay $\le 21$ chunks sacrifice BE throughput on Sc3--Sc4: in Sc3, \texttt{[8]/[14]} miss at 50.6--91.4\%, \texttt{[21]} depresses BE from 0.79 to 0.52, and \texttt{SP-MPS\,[26]} drops to 0.09; in Sc4, plain MPS manages 42.0\%, \texttt{[8]} reaches 74.9--85.2\%, and \texttt{[14]--[26]} limit BE to 0.07--0.65 (vs.\ 0.70/0.75 with idle borrowing). Larger Sc1--Sc2 spikes punish fixed partitions further. On Sc1, $\le 21$ attains 24.4--93.6\%, \texttt{SP-MPS\,[26]} clears 95.6\% at just 0.09 BE, and static \texttt{LegoMPS\,[26]} OOMs BE (1/27 memory; likewise on Sc3--Sc4 and \texttt{[24]/[26]} on Sc2), while dynamic \texttt{LegoMPS} hits 95.7\% with 0.75 BE ($8.3{\times}$ \texttt{SP-MPS\,[26]}, $+47\%$ over \texttt{LegoMPS\,[21]}). On Sc2, all fixed choices fall below 95\% (\texttt{SP-MPS} $\le$92.7\% at 0.06 BE; \texttt{LegoMPS\,[22]} 93.2\% at 0.27 BE; MPS 0.0\%), whereas \texttt{LegoMPS} reaches 95.9\% at 0.61 BE ($10.9{\times}$ \texttt{SP-MPS\,[26]}, $2.3{\times}$ \texttt{LegoMPS\,[22]}, $+92\%$ over \texttt{LegoMPS\,[21]}). Direct rings and chained Graphs outpace matched SP-MPS (\texttt{[14]} 78.4\%/78\,ms vs.\ 62.2\%/257\,ms; \texttt{[21]} 92.3\%/10\,ms vs.\ 83.1\%/31\,ms; Sc1 \texttt{[8]} BE 0.82$\to$0.91), while brief hops onto \texttt{[26]} absorb spikes without starving BE. Two-phase holds (\S\ref{subsec:tier-switch}) slash Sc2 p99 from 571 to 9.5\,ms (87.8$\to$95.9\% attainment at 0.60--0.61 BE; Fig.~\ref{fig:legomps-ablation}b shows $\sim$20\,s downshifts). Plain MPS occasionally edges ahead in BE (e.g., Sc3) but lacks fault containment (\S\ref{subsec:measured-fault-throughput}).

\PHM{Graphs and SM reporting (Table~\ref{tab:sm-count}).} Under Graph SLOs, interception stalls penalize eager baselines (0.0\% on Sc4; 1.2--2.7\% vs.\ 4.0\% \texttt{LegoMPS-eager} on Sc2 with BE 0.47--0.56; TGS/LithOS BE 0.00--0.13 on Sc1, Sc3--Sc4). Eager-to-eager, \texttt{LegoMPS-eager} leads attainment on Sc1--Sc3 (23.5\% vs.\ 16.3--18.8\% Sc1; 44.6\% vs.\ 31.8--34.7\% Sc3) and BE on Sc4 (0.19 vs.\ 0.00--0.16). Table~\ref{tab:sm-count} confirms active-tier SM counts cut DLRM-I speed 40\% post-scale-up (p50 0.44$\to$0.61\,ms), while role-max reporting retains \texttt{[21]} latency.

\input{sections/evaluation/tables/elastic_burst_table}

\PHM{Dynamic burst staircases (Fig.~\ref{fig:legomps-ablation}, Table~\ref{tab:e3-elastic-burst}).} Across the 85\,s R152-I+PPO trace (Fig.~\ref{fig:legomps-ablation}), \texttt{LegoMPS\,[8,14,21]} cuts burst p99 from 173 to 132\,ms while boosting BE throughput by $+49\%$ over \texttt{[21]} (51.5k vs.\ 51.8k in \texttt{Static\,[14]}) at constant code size ($K{=}1$--$4$: 3.78--3.81\,GiB). Under BERT-L staircases (Table~\ref{tab:e3-elastic-burst}), dynamic \texttt{LegoMPS} reaches 95.0\% and 91.3\% attainment vs.\ 83.4\% and 72.2\% for \texttt{SP-MPS\,[21]} at matched BE.

\subsection{Runtime Overhead}\label{subsec:runtime-overhead-e2}

\begin{figure*}[t]
    \centering
    \includegraphics[width=\textwidth]{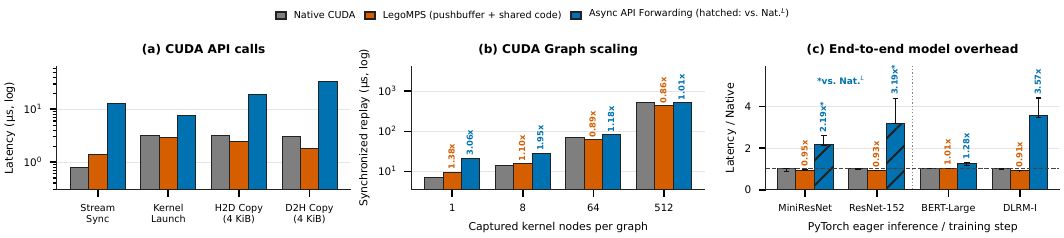}
    \caption{\textbf{Idle A100 80\,GiB overhead} (median of 3, Table~\ref{tab:e2-overhead-detail}), comparing Native CUDA, \textsc{LegoMPS}, and async API forwarding (Fig.~\ref{fig:forwarding-vs-direct}a): (a)~CUDA API calls, (b)~CUDA Graph scaling (labels: Native ratio), and (c)~eager PyTorch (\texttt{LegoMPS\,[26]}, sync, 1 session of 3 runs, min--max whiskers; hatched $^*$ forwarding CNNs normalize to legacy-cuDNN Native$^{L}$).}
    \label{fig:runtime-overhead-e2}
\end{figure*}

\PHM{Microbenchmarks and Graphs (Fig.~\ref{fig:runtime-overhead-e2}a--b, Table~\ref{tab:e2-overhead-detail}).} Writing queues directly avoids RPC serialization. Even with an optimized PhoenixOS~\cite{phoenixos2025} async proxy (\texttt{-O2}, batched replies, handler fast paths, pipelined parsing, adaptive spin polling), forwarding still forces IPC round-trips on synchronous calls (13.04\,$\mu$s \texttt{cudaStreamSynchronize}, 34.08\,$\mu$s 4\,KiB D2H), whereas \textsc{LegoMPS} checks shared flags locally (active/empty stream sync: 1.37/0.40 vs.\ 0.81/0.44\,$\mu$s native). Direct kernel dispatch takes 2.95\,$\mu$s vs.\ 7.79\,$\mu$s forwarding (3.19\,$\mu$s Native, 2.85\,$\mu$s NUMA-pinned Native$^{N}$). Async 4\,KiB copies measure 2.46\,$\mu$s H2D and 1.81\,$\mu$s D2H (vs.\ 2.82/2.62\,$\mu$s Native$^{N}$), while 4.7\,GiB pinned transfers take 3.42 vs.\ 3.59\,s. Prefetching plus $O(1)$ slot updates accelerate 64--800-node Graphs by 11--15\% (0.950 vs.\ 1.112\,$\mu$s/node at 800 nodes).

\PHM{Model workloads (Fig.~\ref{fig:runtime-overhead-e2}c, Table~\ref{tab:e1-solo-calibration}).} On eager PyTorch models, \texttt{LegoMPS\,[26]} stays within 0.91--1.01$\times$ native (solo MiniResNet finishes in 7.58 vs.\ 8.08\,ms Native$^{N}$), whereas forwarding slows to 1.28--3.57$\times$ legacy-cuDNN Native$^{L}$ (2.19$\times$ MiniResNet, 3.19$\times$ R152, up to 5.71$\times$ default Native). Inside a 6/27 A100 slice, \textsc{LegoMPS} retains 103.5--105.5\% (eager), 100.9\% (Graphs), and 100.0\% (ResNet-50 training) native throughput, staying within 1\% of 108-SM native Graph median latency (Table~\ref{tab:e1-solo-calibration}).

\begin{table}[t]
    \centering
    \caption{Idle A100 overhead behind Fig.~\ref{fig:runtime-overhead-e2} ($n{=}3$, Native$^N$: NUMA-pinned; \emph{Eager, one session}: unpinned). Warm \texttt{cudaGetDevice}; async H2D/D2H (end-to-end 2.73/2.01\,$\mu$s); Forwarding CNNs vs.\ Native$^{L}$ (12.47\,ms MiniResNet). \bestlegend\ denote best.}
    \label{tab:e2-overhead-detail}
    \scriptsize
    \setlength{\tabcolsep}{1.7pt}
    \renewcommand{\arraystretch}{0.86}
    \begin{tabular}{@{}lrrrr@{}}
        \toprule
        Benchmark & Native & Native$^{N}$ & LegoMPS & Forwarding \\
        \midrule
        \texttt{cudaGetDevice} ($\mu$s) & 0.057 & 0.055 & 0.116 & \best{0.050} \\
        \texttt{cudaStreamSynchronize} ($\mu$s) & \best{0.81} & -- & 1.37 & 13.04 \\
        Empty-stream synchronization ($\mu$s) & 0.44 & 0.45 & \best{0.40} & 13.33 \\
        \texttt{cudaLaunchKernel} end-to-end ($\mu$s) & 3.19 & \best{2.85} & 2.95 & 7.79 \\
        \texttt{cudaMemcpyAsync} H2D 4\,KiB ($\mu$s) & 3.26 & 2.82 & \best{2.46} & 19.53 \\
        \texttt{cudaMemcpyAsync} D2H 4\,KiB ($\mu$s) & 3.06 & 2.62 & \best{1.81} & 34.08 \\
        \midrule
        Graph 1 node synchronous ($\mu$s) & 7.00 & \best{6.51} & 9.63 & 21.41 \\
        Graph 8 nodes synchronous ($\mu$s) & 14.42 & \best{13.78} & 15.82 & 28.15 \\
        Graph 64 nodes synchronous ($\mu$s) & 69.93 & 69.35 & \best{62.43} & 82.86 \\
        Graph 512 nodes synchronous ($\mu$s) & 513.9 & 513.5 & \best{441.7} & 521.5 \\
        Graph 800 nodes ($\mu$s/node) & 1.112 & 1.112 & \best{0.950} & -- \\
        \midrule
        Pinned 4.7\,GiB transfer (s) & 3.68 & 3.59 & \best{3.42} & -- \\
        MiniResNet (1 process, ms) & 8.19 & 8.08 & \best{7.58} & 33.68 \\
        \midrule
        \emph{Eager, one session} (ms) & Native & Native$^{L}$ & LegoMPS & Forwarding \\
        MiniResNet step & 8.05 & 12.78 & \best{7.63} & 28.01 \\
        ResNet-152 request & 13.93 & 24.89 & \best{12.91} & 79.48 \\
        BERT-L request & 29.00 & \best{28.95} & 29.35 & 37.12 \\
        DLRM-I request & 0.698 & 0.698 & \best{0.638} & 2.491 \\
        \bottomrule
    \end{tabular}
\end{table}

\input{sections/evaluation/tables/solo_calibration_table}

\subsection{Fault Isolation and Recovery}\label{subsec:measured-fault-throughput}

\input{sections/evaluation/tables/fault_timeline_table}

\PHM{Live inference survives failing BE co-tenants (Table~\ref{tab:fault-timeline}).} Injecting all six fault and kill classes beside 50\,req/s R152-I on A100 leaves healthy LS intact across 18/18 runs on both \texttt{[14]} and \texttt{[14,21]}. Plain MPS and SP-MPS crash LS on process kills, traps, corrupted returns, or misaligned stores, while FR-MPS survives only unmapped writes. Because \texttt{[14,21]} frees BE capacity upon exit, LS expands to 84 SMs (post-fault p99 20--21 vs.\ 34--35\,ms on \texttt{[14]}; \texttt{Tenant killed} has no BE wait). Killing LS's own MPS daemon triggers 0.2--4.3\,s inter-request failovers in 2/3 trials on \texttt{[14,21]} (versus 2.4--6.4\,s daemon restart under \texttt{[14]}; 1/3 mid-request fails with error~806). Across 36,378 RTX~3090, 26,269 Ada, and 8,084 A100 requests, zero corrupt inferences occur.

\begin{figure}[t]
    \centering
    \includegraphics[width=\columnwidth]{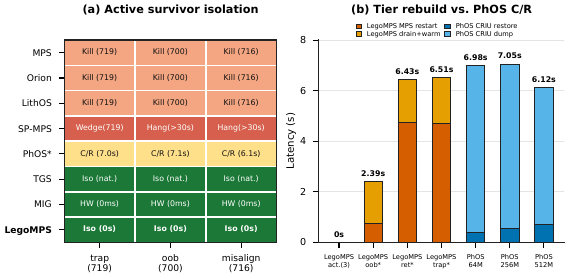}
    \caption{\textbf{A100 fault isolation.} (a)~Co-located LS outcome (\texttt{LegoMPS}: $5/5$ \texttt{[8,14,21]}, $3/3$ \texttt{[14]}, zero active rebuilds; \texttt{PhOS}$^*$ Table~\ref{tab:e3-recovery-detail}). (b)~Deferred rebuild ($^*$; loaded pause $\le 25.3$\,ms, Table~\ref{tab:e3-recovery-detail}; zero pause in \texttt{act.(3)}) vs.\ PhOS C/R ($n{=}3$).}
    \label{fig:fault-survivor-baselines}
\end{figure}

\begin{table}[t]
    \centering
    \caption{Multi-GPU throughput (\% native), kills (100\% survival), and fault isolation across A100, 4500 Ada, and RTX~3090.}
    \label{tab:rtx-isolation-gpus}
    \scriptsize
    \setlength{\tabcolsep}{1.6pt}
    \renewcommand{\arraystretch}{0.86}
    \begin{tabularx}{\columnwidth}{@{}Xccc@{}}
        \toprule
        GPU (architecture) & Eager / Graph (\%) & Switches / Kills & Audit / LS \\
        \midrule
        A100 (sm\_80)      & 103.5--105.5 / 100.9 & -- / 100+300 & 24/24 / 18/18 \\
        4500 Ada (sm\_89)  & 100.1 / 100.8        & 1,120 / 100+100 & 24/24 / 18/18 \\
        3090 (sm\_86)      & 98.0 / 101.7         & 1,120 / 100+100 & 24/24 / 18/18 \\
        \bottomrule
    \end{tabularx}
\end{table}

\begin{table}[t]
    \centering
    \caption{A100 deferred rebuild vs.\ PhOS C/R ($n{=}5/3$; \emph{Loaded} $\le 25.3$\,ms, \texttt{oob} $\le 4.8$\,ms). \bestlegend\ denote best.}
    \label{tab:e3-recovery-detail}
    \scriptsize
    \setlength{\tabcolsep}{0.9pt}
    \renewcommand{\arraystretch}{0.86}
    \begin{tabular}{@{}llrrr@{}}
        \toprule
        System & Fault / Size & OK & Rebuild/Dump & Total (+Attach/Rest.) \\
        \midrule
        LegoMPS idle & \texttt{trap} (719) & 5/5 & 6220 (6168--6260) & 7277 (7235--7315) \\
        LegoMPS idle & \texttt{oob} (700) & 5/5 & \best{2294 (2236--2459)} & \best{3352 (3254--3527)} \\
        LegoMPS idle & \texttt{ret\_smash\_mis} & 5/5 & 6217 (6137--6272) & 7274 (7204--7339) \\
        LegoMPS loaded & \texttt{trap} (719) & 5/5 & 6512 (6448--6635) & 7610 (7515--7853) \\
        LegoMPS loaded & \texttt{oob} (700) & 5/5 & 2388 (1824--2797) & 3436 (2891--3864) \\
        LegoMPS loaded & \texttt{ret\_smash\_mis} & 5/5 & 6433 (6411--6462) & 7460 (7428--7529) \\
        \midrule
        PhOS C/R & 64\,MiB dump/+wall & 3/3 & 6570 (6347--6682) & 6979 (+407) \\
        PhOS C/R & 256\,MiB dump/+wall & 3/3 & 6501 (6373--6615) & 7052 (+549) \\
        PhOS C/R & 512\,MiB dump/+wall & 3/3 & 5402 (5311--5485) & 6125 (+726) \\
        \bottomrule
    \end{tabular}
\end{table}

\PHM{Off-path recovery vs.\ C/R (Fig.~\ref{fig:fault-survivor-baselines}, Table~\ref{tab:e3-recovery-detail}).} Faults terminate co-tenants under MPS, Orion, LithOS, and SP-MPS, while \texttt{SP-MPS+FR} misses traps, misaligned stores, and non-UVM OOB writes (Fig.~\ref{fig:fault-survivor-baselines}a). By rebuilding off-path after isolating the offender, \textsc{LegoMPS} bounds LS stalls to $\le 25.3$\,ms (Fig.~\ref{fig:fault-survivor-baselines}b); idle/loaded rebuild completes in 2.29--2.39\,s on \texttt{oob} (3.35--3.44\,s with attach) and 6.22--6.51\,s when preempting warps for 4.7--4.9\,s (7.27--7.61\,s total), vs.\ 6.13--7.05\,s stop-the-world PhOS C/R.

\PHM{Multi-GPU robustness (Table~\ref{tab:rtx-isolation-gpus}).} Across RTX~4500 Ada and RTX~3090, all 24/24 fault audits and 18/18 live workloads pass (p99 24$\to$29--31\,ms Ada, 66--69$\to$78--79\,ms 3090), spanning every fault class in Fig.~\ref{fig:arch-isolation-matrix} plus 100--300 kills/GPU and 1,120 tier transitions with 100\% survival. On A100, 129 of 131 probes contain damage to the offender (repeated kills gate same-role attaches beyond 15\,s so failing jobs exit first, \S\ref{subsec:uvm-guardians}), while 2 host-ring writes leak (\S\ref{sec:discussion}).

\subsection{Startup, Footprint, and Code Coverage}\label{subsec:costs-scope}

\input{sections/evaluation/tables/costs_table}

\begin{table}[t]
    \centering
    \caption{Audit of 1,744 \texttt{sm\_80} cubins (55,852 functions).}
    \label{tab:sass-corpus-audit}
    \scriptsize
    \setlength{\tabcolsep}{1.2pt}
    \renewcommand{\arraystretch}{0.86}
    \begin{tabularx}{\columnwidth}{@{}lr>{\raggedright\arraybackslash}X@{}}
        \toprule
        Outcome & Functions & Breakdown \\
        \midrule
        Shared (sealed) & 54,989 & 98.5\% (38,235 built-in calls, 2,144 cuBLASLt leaves) \\
        Local context & 863 & 1.5\%: 55 \texttt{RET}+\texttt{BRX}, 153 \texttt{CALL.reg}, 109 \texttt{BRXU/X}; 538 tex/surf, 8 switch \\
        \bottomrule
    \end{tabularx}
\end{table}

\PHM{Startup, memory, and code coverage (Fig.~\ref{fig:legomps-ablation}c, Tables~\ref{tab:costs}, \ref{tab:sass-corpus-audit}).} Booting $K{=}1$--$3$ server tiers completes in 1.15--1.83\,s, adding 1.5--2.6\,s of client setup over native at $K{=}1$ and 3.2--5.3\,s at $K{=}3$. Deduplicating RO instructions caps code footprint at 3.78--3.81\,GiB across $K{=}1$--$4$ instead of scaling to 7.50--18.76\,GiB unshared (Fig.~\ref{fig:legomps-ablation}c), preserving 19.73 vs.\ 19.13\,GiB of vLLM KV cache at $K{=}4$. An idle server consumes 276\,MiB at $K{=}1$ (348\,MiB for $K{=}2$--$4$); on active R152-I+PPO, \textsc{LegoMPS} occupies 2,205--3,829\,MiB vs.\ 1,394\,MiB for \texttt{SP-MPS\,[14]} and 1,582\,MiB native (Table~\ref{tab:costs}). Auditing 55,852 functions across 1,744 \texttt{sm\_80} cubins seals 98.5\% (54,989) onto shared pages, leaving 1.5\% (863) context-local (Table~\ref{tab:sass-corpus-audit}).

%% file: sections/evaluation/tables/elastic_burst_table.tex
\begin{table}[t]
    \centering
    \caption{Burst adaptation with CUDA Graphs on an A100 (BERT-L FP32+BF16, 150\,ms SLO, three seeds): median and p99 service latency (ms), SLO attainment (\%), BE throughput (samples/s; solo 290.1), and triggered switches. \bestlegend\ highlight the top result per metric.}
    \label{tab:e3-elastic-burst}
    \scriptsize
    \setlength{\tabcolsep}{1.8pt}
    \renewcommand{\arraystretch}{0.88}
    \begin{tabular}{@{}lrrrrr@{}}
        \toprule
        Sharing system & p50 & p99 & Attainment (\%) & BE/s & Switches \\
        \midrule
        \multicolumn{6}{@{}l}{\emph{Primary staircase (7.5$\to$22.5$\to$7.5\,req/s, $3\times$ burst)}} \\
        Plain MPS (graph) & 1239.0 & 8778.2 & 40.5 (38.3--42.5) & \best{191.3} & 0 \\
        SP-MPS [14] (graph) & 4303.4 & 18999.1 & 31.6 (28.5--33.3) & 181.0 & 0 \\
        SP-MPS [21] (graph) & \best{53.6} & 492.1 & 83.4 (82.5--84.6) & 108.3 & 0 \\
        LegoMPS [8,14,21,26] & 55.7 & \best{233.5} & \best{95.0 (94.5--95.6)} & 108.1 & 22 \\
        \midrule
        \multicolumn{6}{@{}l}{\emph{Secondary staircase (6.0$\to$24.0$\to$6.0\,req/s, $4\times$ burst)}} \\
        Plain MPS (graph) & 3319.9 & 13332.8 & 33.2 (31.6--34.6) & \best{195.6} & 0 \\
        SP-MPS [14] (graph) & 7333.6 & 24361.4 & 26.9 (24.2--28.5) & 181.7 & 0 \\
        SP-MPS [21] (graph) & 72.0 & 589.5 & 72.2 (70.3--74.8) & 108.8 & 0 \\
        LegoMPS [8,14,21,26] & \best{58.8} & \best{298.9} & \best{91.3 (90.5--92.2)} & 116.3 & 21 \\
        \bottomrule
    \end{tabular}
\end{table}

%% file: sections/evaluation/tables/solo_calibration_table.tex
\begin{table}[t]
    \centering
    \caption{Standalone Graph latency calibration on A100 80\,GiB (200 requests; Qwen3-1.7B-I: 22 requests at 0.4\,req/s; median across three runs). BERT-L served as our initial Sc2 candidate; R50 measured 1.374/1.414\,ms (p50/p99) over 300 requests under a 5.5\,ms SLO. Solo Graph BE throughput (Fig.~\ref{fig:dynamic-frontier}): PPO 69,566, VGG-19 1,005, R152-T 329\,samples/s. \bestlegend\ denote best.}
    \label{tab:e1-solo-calibration}
    \scriptsize
    \setlength{\tabcolsep}{3.0pt}
    \renewcommand{\arraystretch}{0.88}
    \begin{tabular}{@{}lrrrrrr@{}}
        \toprule
        & \multicolumn{2}{c}{Native (108 SM)} & \multicolumn{2}{c}{SP-MPS [26]} & \multicolumn{2}{c}{LegoMPS [26]} \\
        Workload & p50 & p99 & p50 & p99 & p50 & p99 \\
        \midrule
        R152-I (ms) & \best{5.99} & \best{6.04} & 6.35 & 6.38 & 6.04 & 6.09 \\
        BERT-L (ms) & \best{28.90} & \best{29.00} & 29.69 & 29.78 & 29.14 & 29.29 \\
        DLRM-I (ms) & \best{0.343} & \best{0.349} & 0.358 & 0.367 & \best{0.343} & 0.351 \\
        Qwen3-1.7B-I end-to-end (ms) & 1073 & \best{1101} & 1175 & 1208 & \best{1063} & 1118 \\
        Qwen3-1.7B-I TTFT (ms) & 32.9 & -- & 32.9 & -- & \best{31.4} & -- \\
        \bottomrule
    \end{tabular}
\end{table}

%% file: sections/evaluation/tables/fault_timeline_table.tex
\begin{table}[t]
    \centering
    \caption{\textbf{Co-located LS inference beside faulting BE tenants} (A100 with FR-MPS, 50\,req/s R152-I over 40\,s, fault injected at $t{=}10$\,s, $n{=}3$). \ding{51}: healthy LS execution with before$\to$after p99 (ms); \ding{55}: LS terminated. $^a$Measured without BE switch holds (2/3 hit drain stalls, third 20\,ms; enabling BE holds removes this stall). $^b$2/3 survive between requests; 1/3 fails in-flight (error~806). \bestlegend\ denote best.}
    \label{tab:fault-timeline}
    \scriptsize
    \setlength{\tabcolsep}{0.6pt}
    \renewcommand{\arraystretch}{0.88}
    \begin{tabular}{@{}lllll@{}}
        \toprule
        BE fault & MPS+FR & SP-MPS+FR [14] & LegoMPS [14] & LegoMPS [14,21] \\
        \midrule
        \texttt{trap} (\texttt{BPT.TRAP}) & \ding{55} & \ding{55} & \ding{51} 29$\to$34 & \best{\ding{51} 40$\to$20} \\
        Misaligned store & \ding{55} & \ding{55} & \ding{51} 26$\to$35 & \best{\ding{51} 34$\to$20} \\
        Unmapped store & \best{\ding{51} 18$\to$20} & \ding{51} 29$\to$37 & \ding{51} 26$\to$34 & \ding{51} 46$\to$20 \\
        Corrupted return & \ding{55} & \ding{55} & \ding{51} 26$\to$34 & \best{\ding{51} 28$\to$21} \\
        Tenant killed & \ding{55} & \ding{55} & \best{\ding{51} 26$\to$34} & \ding{51} 40$\to$543$^a$ \\
        Executor killed & -- & -- & \ding{51} 26$\to$34 & \best{\ding{51} 40$\to$20} \\
        \midrule
        LS's MPS server killed & \ding{55} & \ding{55} & 2/3, 2.4--6.4\,s$^b$ & \best{2/3, 0.2--4.3\,s$^b$} \\
        \bottomrule
    \end{tabular}
\end{table}

%% file: sections/evaluation/tables/costs_table.tex
\begin{table}[t]
    \centering
    \caption{A100 startup latency and GPU memory footprint ($n{=}3$, R152-I+PPO, \texttt{SP-MPS\,[14]} 276\,MiB baseline; startup $K{=}1$--$3$, footprint $K{=}1$--$4$). \bestlegend\ denote best.}
    \label{tab:costs}
    \scriptsize
    \setlength{\tabcolsep}{3.0pt}
    \renewcommand{\arraystretch}{0.84}
    \begin{tabular}{@{}lrrr@{}}
        \toprule
        \multicolumn{4}{@{}l}{\emph{Control-plane startup until warm executors are ready (s)}} \\
        Tiers & Total & MPS + partitions & Executor warm-up \\
        $K{=}1$ [14] & 1.15 & 0.31 & 0.71 \\
        $K{=}2$ [8,21] & 1.42 & 0.58 & 0.70 \\
        $K{=}3$ [8,14,21] & 1.83 & 0.88 & 0.80 \\
        \midrule
        \multicolumn{4}{@{}l}{\emph{Application time to first inference, s (\texttt{cuInit} attach, ms)}} \\
        Model & Native & LegoMPS $K{=}1$ & LegoMPS $K{=}3$ \\
        ResNet-152 & \best{3.75 (147)} & 5.29 (384) & 6.96 (1,354) \\
        BERT-L & \best{8.70 (134)} & 10.29 (398) & 12.21 (1,336) \\
        DLRM-I & \best{2.29 (145)} & 4.10 (375) & 5.75 (1,329) \\
        Qwen3-1.7B-I (vLLM) & \best{26.49 (129)} & 29.05 (394) & 31.80 (1,458) \\
        \midrule
        \multicolumn{4}{@{}l}{\emph{Device memory overhead relative to an idle GPU (MiB)}} \\
        Setup & Idle server & LS + BE active & \\
        Native & -- & 1,582 & \\
        SP-MPS [14] & \best{276} & \best{1,394} & \\
        LegoMPS $K{=}1$ [14] & \best{276} & 2,205 & \\
        LegoMPS $K{=}2$ [8,21] & 348 & 2,877 & \\
        LegoMPS $K{=}3$ [8,14,21] & 348 & 3,240 & \\
        LegoMPS $K{=}4$ [8,14,21,26] & 348 & 3,829 & \\
        \bottomrule
    \end{tabular}
\end{table}

%% file: sections/discussion/text.tex
\PHM{Adopting direct queues in proxy systems.} Existing API-remoting and checkpoint/restore frameworks---such as PhoenixOS~\cite{phoenixos2025}, Cricket~\cite{Cricket2021}, and rCUDA~\cite{DBLP:conf/ccgrid/ReanoSD17}---can drop in \textsc{LegoMPS}'s submission pipeline (\S\ref{sec:direct-submission}: channel discovery, differential templates, and local ordering) so RPC handles setup while steady-state kernels and Graphs avoid IPC.

\PHM{Cache and DRAM bandwidth interference.} Spatial partitions isolate compute units and command queues rather than shared L2 capacity, DRAM bandwidth, or board resets (\S\ref{subsec:limitations-existing-works}). Memory-throttling schemes including SGDRC~\cite{Zhang2025a}, L2 persistence~\cite{cuda-programming-guide}, or pacing~\cite{Foteini2024} stack orthogonally atop \textsc{LegoMPS}, while hardware MIG~\cite{nvidia-mig,Li2022,Zhang2023} provides outer hardware isolation.

\PHM{Sandboxing host-side ring memory.} While \textsc{LegoMPS} contains GPU code errors, DMA faults, UVM traps, and crashes, zero-hop submission leaves command rings writable within client memory. Existing intra-process sandboxes---Hodor~\cite{Hedayati2019Hodor}, ERIM~\cite{DBLP:conf/uss/Vahldiek-Oberwagner19}, lwC~\cite{Litton2016lwC}, or RLBox~\cite{Narayan2020RLBox}---can guard host rings without reintroducing launch IPC (\S\ref{subsec:limitations-existing-works}).

%% file: sections/related-work/text.tex
\PHM{Multiplexing GPUs with monolithic contexts.} Prior sharing systems execute tenants inside single contexts or shared MPS daemons: TGS relies on time slicing~\cite{Wu2023}; Orion and MuxFlow throttle or schedule MPS~\cite{Foteini2024,Liu2024}; Tally isolates thread blocks~\cite{Zhao2025Tally}; Paella schedules chunks~\cite{Ng2023}; REEF and XSched preempt kernels~\cite{Han2022,Shen2025XSched}; Bullet splits LLM prefill and decode~\cite{Bullet2026}; $\mu$Share reshapes co-located kernels~\cite{muShare2026}; LithOS applies per-launch TPC masks~\cite{Coppock2025}; SGDRC controls SMs and DRAM bandwidth~\cite{Zhang2025a}; MISO adapts MIG profiles~\cite{Li2022MISO}; \texttt{libsmctrl}~\cite{Bakita2023} and CUDA Green Contexts~\cite{cuda-docs} bind SM subsets without error boundaries; and Gdev~\cite{Kato2012Gdev}, GPUvm~\cite{Suzuki2014GPUvm}, and NEON~\cite{Menychtas2014NEON} modify OS drivers or VMMs.

\PHM{CUDA API remoting.} Forwarding frameworks~\cite{vCUDA2012,DBLP:conf/ccgrid/ReanoSD17,Cricket2021,phoenixos2025} proxy driver calls across IPC or network links, incurring round-trip and serialization delays that slow tiny kernel dispatches and disrupt CUDA Graphs~\cite{DBLP:conf/asplos/ChenCZXFC0SHC26}. Whereas network pooling targets cross-node disaggregation~\cite{DBLP:conf/ccgrid/ReanoSD17,Cricket2021} and trace tools replay offline captures~\cite{YanKG26}, \textsc{LegoMPS} emits launch packets straight into exported queues (\S\ref{subsec:why-not-forward}) backed by one RO code page~\cite{Guo2024}, keeping pointers and Graphs native.

\PHM{GPU fault containment and recovery.} Checkpoint/restore engines~\cite{Shukla2022,Yang2024,Cricket2021,phoenixos2025} recover failed jobs over multi-second pauses (Table~\ref{tab:e3-recovery-detail}) rather than protecting healthy peers. Guardian~\cite{Pavlidakis2024a} relies on source instrumentation, whereas FR-MPS~\cite{DBLP:journals/corr/abs-2605-26461} modifies \texttt{nvidia-uvm} solely for page faults, leaving traps, exiting stores, corrupted returns~\cite{Guo2024}, copy faults, and kills exposed. Combining split-context execution with SASS sealing, separate copy engines, UVM hardening, and raw-syscall guardians (\S\ref{sec:fault-sealing}), \textsc{LegoMPS} insulates co-tenants and reconstructs degraded partitions off-path.

\PHM{Reverse-engineering GPU internals.} Recent work documents NVIDIA runlists, QMDs, and partitioning~\cite{Bakita2024,Bakita2025}, decodes command streams~\cite{YanKG26}, characterizes GPU TLBs and MIG limits~\cite{Zhang2023}, and uncovers executable code pages alongside return-oriented hazards~\cite{Guo2024}, directly motivating \textsc{LegoMPS}'s differential probing, shared instruction page, binary sealing, and SP-MPS tiers.

%% file: sections/conclusion/text.tex
\textsc{LegoMPS} bridges elastic GPU sharing and fault containment by decoupling context ownership from replaceable SP-MPS executors beneath the Driver API. Zero-hop direct submission, shared read-only code pages, static binary sealing, guardian-backed crash drain, and SLO-guided routing reallocate SMs cleanly without kernel modifications. Across A100 benchmarks, \textsc{LegoMPS} matches native CUDA Graphs within 1\%, runs eager PyTorch at $0.91$--$1.01\times$ native (vs.\ $1.28$--$5.71\times$ forwarding), keeps kernel code memory flat, hits $95.7$--$98.5\%$ SLOs with up to $10.9{\times}$ \texttt{SP-MPS\,[26]} BE throughput, and protects live inference across 18/18 faults and kills per GPU (A100, 4500 Ada, RTX~3090) with zero corrupted outputs.

%% file: references.bib
@InProceedings{Wu2023,
  author    = {Bingyang Wu and Zili Zhang and Zhihao Bai and Xuanzhe Liu and Xin Jin},
  booktitle = {20th {USENIX} Symposium on Networked Systems Design and Implementation, {NSDI} 2023, Boston, MA, April 17-19, 2023},
  title     = {Transparent {GPU} Sharing in Container Clouds for Deep Learning Workloads},
  year      = {2023},
  date		= {2023},
  editor    = {Mahesh Balakrishnan and Manya Ghobadi},
  pages     = {69--85},
  publisher = {{USENIX} Association},
  bibsource = {dblp computer science bibliography, https://dblp.org},
  url       = {https://www.usenix.org/conference/nsdi23/presentation/wu},
}

@InProceedings{Bai2020,
  author    = {Zhihao Bai and Zhen Zhang and Yibo Zhu and Xin Jin},
  booktitle = {14th {USENIX} Symposium on Operating Systems Design and Implementation, {OSDI} 2020, Virtual Event, November 4-6, 2020},
  title     = {{PipeSwitch}: Fast Pipelined Context Switching for Deep Learning Applications},
  year      = {2020},
  date		= {2020},
  pages     = {499--514},
  publisher = {{USENIX} Association},
  bibsource = {dblp computer science bibliography, https://dblp.org},
  url       = {https://www.usenix.org/conference/osdi20/presentation/bai},
}

@InProceedings{Bakita2023,
  author    = {Joshua Bakita and James H. Anderson},
  booktitle = {29th {IEEE} Real-Time and Embedded Technology and Applications Symposium, {RTAS} 2023, San Antonio, TX, USA, May 9-12, 2023},
  title     = {Hardware Compute Partitioning on {NVIDIA} {GPUs}},
  year      = {2023},
  pages     = {54--66},
  publisher = {{IEEE}},
  bibsource = {dblp computer science bibliography, https://dblp.org},
  doi       = {10.1109/RTAS58335.2023.00012},
}

@InProceedings{Zhang2022a,
  author    = {Yongkang Zhang and Yinghao Yu and Wei Wang and Qiukai Chen and Jie Wu and Zuowei Zhang and Jiang Zhong and Tianchen Ding and Qizhen Weng and Lingyun Yang and Cheng Wang and Jian He and Guodong Yang and Liping Zhang},
  booktitle = {Proceedings of the 13th Symposium on Cloud Computing, SoCC 2022, San Francisco, California, November 7-11, 2022},
  title     = {Workload consolidation in alibaba clusters: the good, the bad, and the ugly},
  year      = {2022},
  editor    = {Ada Gavrilovska and Deniz Altinb{\"{u}}ken and Carsten Binnig},
  pages     = {210--225},
  publisher = {{ACM}},
  bibsource = {dblp computer science bibliography, https://dblp.org},
  doi       = {10.1145/3542929.3563465},
}

@InProceedings{Li2022,
  author    = {Baolin Li and Vijay Gadepally and Siddharth Samsi and Devesh Tiwari},
  booktitle = {{IEEE} International Parallel and Distributed Processing Symposium, {IPDPS} Workshops 2022, Lyon, France, May 30 - June 3, 2022},
  title     = {Characterizing Multi-Instance {GPU} for Machine Learning Workloads},
  year      = {2022},
  pages     = {724--731},
  publisher = {{IEEE}},
  bibsource = {dblp computer science bibliography, https://dblp.org},
  doi       = {10.1109/IPDPSW55747.2022.00124},
}

@InProceedings{Han2022,
  author    = {Mingcong Han and Hanze Zhang and Rong Chen and Haibo Chen},
  booktitle = {16th {USENIX} Symposium on Operating Systems Design and Implementation, {OSDI} 2022, Carlsbad, CA, USA, July 11-13, 2022},
  title     = {Microsecond-scale Preemption for Concurrent {GPU-accelerated} {DNN} Inferences},
  year      = {2022},
  editor    = {Marcos K. Aguilera and Hakim Weatherspoon},
  pages     = {539--558},
  publisher = {{USENIX} Association},
  bibsource = {dblp computer science bibliography, https://dblp.org},
  url       = {https://www.usenix.org/conference/osdi22/presentation/han},
}

@InProceedings{He2016,
  author    = {Kaiming He and Xiangyu Zhang and Shaoqing Ren and Jian Sun},
  booktitle = {2016 {IEEE} Conference on Computer Vision and Pattern Recognition, {CVPR} 2016, Las Vegas, NV, USA, June 27-30, 2016},
  title     = {Deep Residual Learning for Image Recognition},
  year      = {2016},
  pages     = {770--778},
  publisher = {{IEEE} Computer Society},
  bibsource = {dblp computer science bibliography, https://dblp.org},
  doi       = {10.1109/CVPR.2016.90},
}

@InProceedings{Weng2022,
  author    = {Qizhen Weng and Wencong Xiao and Yinghao Yu and Wei Wang and Cheng Wang and Jian He and Yong Li and Liping Zhang and Wei Lin and Yu Ding},
  booktitle = {19th {USENIX} Symposium on Networked Systems Design and Implementation, {NSDI} 2022, Renton, WA, USA, April 4-6, 2022},
  title     = {{MLaaS} in the Wild: Workload Analysis and Scheduling in Large-Scale Heterogeneous {GPU} Clusters},
  year      = {2022},
  editor    = {Amar Phanishayee and Vyas Sekar},
  pages     = {945--960},
  publisher = {{USENIX} Association},
  bibsource = {dblp computer science bibliography, https://dblp.org},
  url       = {https://www.usenix.org/conference/nsdi22/presentation/weng},
}

@InProceedings{Li2026Alibaba,
  author    = {Suyi Li and Lingyun Yang and Haoxuan Yu and Sheng Yao and Tianyuan Wu and Xiaoxiao Jiang and Hanfeng Lu and Kangjin Wang and Chenhao Wang and Shenglin Xu and Lun Wang and Qingyang Duan and Shenghao Liang and Xiu Lin and Meng Zhang and Wenchao Wu and Yinghao Yu and Guodong Yang and Liping Zhang and Wei Wang},
  booktitle = {20th {USENIX} Symposium on Operating Systems Design and Implementation, {OSDI} 2026, Seattle, WA, USA, July 2026},
  title     = {Heterogeneity at Hyperscale: Characterization and Scheduling of Large Production {AI} Clusters at Alibaba (Operational Systems)},
  year      = {2026},
  isbn      = {978-1-939133-55-7},
  pages     = {2187--2203},
  publisher = {{USENIX} Association},
  address   = {Seattle, WA, USA},
  url       = {https://www.usenix.org/conference/osdi26/presentation/li-suyi},
}

@Misc{nvidia-mps,
  author = {NVIDIA},
  title  = {{NVIDIA} Multi-Process Service},
  howpublished = {\url{https://docs.nvidia.com/deploy/mps/index.html}},
  year={2024},
  date={2024},
}

@InProceedings{Foteini2024,
  author       = {Foteini Strati and Xianzhe Ma and Ana Klimovic},
  title        = {Orion: Interference-aware, Fine-grained {GPU} Sharing for {ML} Applications},
  booktitle    = {Proceedings of the Nineteenth European Conference on Computer Systems, EuroSys 2024, Athens, Greece, April 22-25, 2024},
  pages        = {1075--1092},
  publisher    = {{ACM}},
  year         = {2024},
  url          = {https://doi.org/10.1145/3627703.3629578},
  doi          = {10.1145/3627703.3629578},
  bibsource    = {dblp computer science bibliography, https://dblp.org},
}

@InProceedings{Wu2017,
  author    = {Bo Wu and Xu Liu and Xiaobo Zhou and Changjun Jiang},
  booktitle = {Proceedings of the Twenty-Second International Conference on Architectural Support for Programming Languages and Operating Systems, {ASPLOS} 2017, Xi'an, China, April 8-12, 2017},
  title     = {{FLEP:} Enabling Flexible and Efficient Preemption on {GPUs}},
  year      = {2017},
  editor    = {Yunji Chen and Olivier Temam and John Carter},
  pages     = {483--496},
  publisher = {{ACM}},
  bibsource = {dblp computer science bibliography, https://dblp.org},
  doi       = {10.1145/3037697.3037742},
}

@InProceedings{Ng2023,
  author    = {Kelvin K. W. Ng and Henri Maxime Demoulin and Vincent Liu},
  booktitle = {Proceedings of the 29th Symposium on Operating Systems Principles, {SOSP} 2023, Koblenz, Germany, October 23-26, 2023},
  title     = {Paella: Low-latency Model Serving with Software-defined {GPU} Scheduling},
  year      = {2023},
  editor    = {Jason Flinn and Margo I. Seltzer and Peter Druschel and Antoine Kaufmann and Jonathan Mace},
  pages     = {595--610},
  publisher = {{ACM}},
  bibsource = {dblp computer science bibliography, https://dblp.org},
  doi       = {10.1145/3600006.3613163},
}

@InProceedings{Zhang2023,
  author    = {Zhang, Zhenkai and Allen, Tyler and Yao, Fan and Gao, Xing and Ge, Rong},
  booktitle = {Proceedings of the 2023 ACM SIGSAC Conference on Computer and Communications Security},
  title     = {{TunneLs} for Bootlegging: Fully Reverse-Engineering {GPU} {TLBs} for Challenging Isolation Guarantees of {NVIDIA} {MIG}},
  year      = {2023},
  address   = {New York, NY, USA},
  pages     = {960–974},
  publisher = {Association for Computing Machinery},
  series    = {CCS '23},
  doi       = {10.1145/3576915.3616672},
  isbn      = {9798400700507},
  location  = {, Copenhagen, Denmark,},
  numpages  = {15},
  url       = {https://doi.org/10.1145/3576915.3616672},
}

@InProceedings{Robroek2024,
  author    = {Ties Robroek and Ehsan Yousefzadeh{-}Asl{-}Miandoab and Pinar T{\"{o}}z{\"{u}}n},
  booktitle = {Proceedings of the 4th Workshop on Machine Learning and Systems, EuroMLSys 2024, Athens, Greece, 22 April 2024},
  title     = {An Analysis of Collocation on {GPUs} for Deep Learning Training},
  year      = {2024},
  pages     = {81--90},
  publisher = {{ACM}},
  bibsource = {dblp computer science bibliography, https://dblp.org},
  doi       = {10.1145/3642970.3655827},
}

@Article{Liu2024,
  author    = {Xuanzhe Liu and Yihao Zhao and Shufan Liu and Xiang Li and Yibo Zhu and Xin Liu and Xin Jin},
  journal   = {Sci. China Inf. Sci.},
  title     = {{MuxFlow}: efficient {GPU} sharing in production-level clusters with more than 10000 {GPUs}},
  year      = {2024},
  number    = {12},
  volume    = {67},
  bibsource = {dblp computer science bibliography, https://dblp.org},
  doi       = {10.1007/S11432-024-4227-2},
}

@InProceedings{Bakita2024,
  author    = {Joshua Bakita and James H. Anderson},
  booktitle = {30th {IEEE} Real-Time and Embedded Technology and Applications Symposium, {RTAS} 2024, Hong Kong, May 13-16, 2024},
  title     = {Demystifying {NVIDIA} {GPU} Internals to Enable Reliable {GPU} Management},
  year      = {2024},
  pages     = {294--305},
  publisher = {{IEEE}},
  bibsource = {dblp computer science bibliography, https://dblp.org},
  doi       = {10.1109/RTAS61025.2024.00031},
}

@InProceedings{Zhang2025a,
  author    = {Yongkang Zhang and Haoxuan Yu and Chenxia Han and Cheng Wang and Baotong Lu and Yunzhe Li and Zhifeng Jiang and Yang Li and Xiaowen Chu and Huaicheng Li},
  booktitle = {Proceedings of the 30th {ACM} {SIGPLAN} Annual Symposium on Principles and Practice of Parallel Programming, PPoPP 2025, Las Vegas, NV, USA, March 1-5, 2025},
  title     = {{SGDRC:} Software-Defined Dynamic Resource Control for Concurrent {DNN} Inference on {NVIDIA} {GPUs}},
  year      = {2025},
  pages     = {267--281},
  publisher = {{ACM}},
  bibsource = {dblp computer science bibliography, https://dblp.org},
  doi       = {10.1145/3710848.3710863},
}

@InProceedings{Zhang2024,
  author    = {Zhenkai Zhang and Kunbei Cai and Yanan Guo and Fan Yao and Xing Gao},
  booktitle = {33rd {USENIX} Security Symposium, {USENIX} Security 2024, Philadelphia, PA, USA, August 14-16, 2024},
  title     = {{Invalidate+Compare}: {A} Timer-Free {GPU} Cache Attack Primitive},
  year      = {2024},
  editor    = {Davide Balzarotti and Wenyuan Xu},
  publisher = {{USENIX} Association},
  bibsource = {dblp computer science bibliography, https://dblp.org},
  url       = {https://www.usenix.org/conference/usenixsecurity24/presentation/zhang-zhenkai},
}

@InProceedings{Lee2022,
  author    = {Jaewon Lee and Yonghae Kim and Jiashen Cao and Euna Kim and Jaekyu Lee and Hyesoon Kim},
  booktitle = {{ISCA} '22: The 49th Annual International Symposium on Computer Architecture, New York, New York, USA, June 18 - 22, 2022},
  title     = {Securing {GPU} via region-based bounds checking},
  year      = {2022},
  editor    = {Valentina Salapura and Mohamed Zahran and Fred Chong and Lingjia Tang},
  pages     = {27--41},
  publisher = {{ACM}},
  bibsource = {dblp computer science bibliography, https://dblp.org},
  doi       = {10.1145/3470496.3527420},
}

@InProceedings{phoenixos2025,
  author       = {Xingda Wei and Zhuobin Huang and Tianle Sun and Yingyi Hao and Rong Chen and Mingcong Han and Jinyu Gu and Haibo Chen},
  editor       = {Youjip Won and Youngjin Kwon and Ding Yuan and Rebecca Isaacs},
  title        = {{PhoenixOS}: Concurrent {OS-level} {GPU} Checkpoint and Restore with Validated Speculation},
  booktitle    = {Proceedings of the {ACM} {SIGOPS} 31st Symposium on Operating Systems Principles, {SOSP} 2025, Lotte Hotel World, Seoul, Republic of Korea, October 13-16, 2025},
  pages        = {996--1013},
  publisher    = {{ACM}},
  year         = {2025},
  url          = {https://doi.org/10.1145/3731569.3764813},
  doi          = {10.1145/3731569.3764813},
  bibsource    = {dblp computer science bibliography, https://dblp.org},
}

@InProceedings{Pavlidakis2024a,
  author    = {Manos Pavlidakis and Giorgos Vasiliadis and Stelios Mavridis and Anargyros Argyros and Antony Chazapis and Angelos Bilas},
  booktitle = {Proceedings of the 25th International Middleware Conference, {MIDDLEWARE} 2024, Hong Kong, SAR, China, December 2-6, 2024},
  title     = {Guardian: Safe {GPU} Sharing in Multi-Tenant Environments},
  year      = {2024},
  editor    = {Jiannong Cao and Zhi Jin and Valerio Schiavoni and Janick Edinger},
  pages     = {313--326},
  publisher = {{ACM}},
  bibsource = {dblp computer science bibliography, https://dblp.org},
  doi       = {10.1145/3652892.3700768},
}

@InProceedings{Yang2024,
  author    = {Yanning Yang and Dong Du and Haitao Song and Yubin Xia},
  booktitle = {Proceedings of the 2024 {ACM} Symposium on Cloud Computing, SoCC 2024, Redmond, WA, USA, November 20-22, 2024},
  title     = {On-demand and Parallel Checkpoint/Restore for {GPU} Applications},
  year      = {2024},
  pages     = {415--433},
  publisher = {{ACM}},
  bibsource = {dblp computer science bibliography, https://dblp.org},
  doi       = {10.1145/3698038.3698510},
}

@InProceedings{Paszke2019,
  author    = {Adam Paszke and Sam Gross and Francisco Massa and Adam Lerer and James Bradbury and Gregory Chanan and Trevor Killeen and Zeming Lin and Natalia Gimelshein and Luca Antiga and Alban Desmaison and Andreas K{\"{o}}pf and Edward Z. Yang and Zachary DeVito and Martin Raison and Alykhan Tejani and Sasank Chilamkurthy and Benoit Steiner and Lu Fang and Junjie Bai and Soumith Chintala},
  booktitle = {Advances in Neural Information Processing Systems 32: Annual Conference on Neural Information Processing Systems 2019, NeurIPS 2019, December 8-14, 2019, Vancouver, BC, Canada},
  title     = {{PyTorch}: An Imperative Style, High-Performance Deep Learning Library},
  year      = {2019},
  editor    = {Hanna M. Wallach and Hugo Larochelle and Alina Beygelzimer and Florence d'Alch{\'{e}}{-}Buc and Emily B. Fox and Roman Garnett},
  pages     = {8024--8035},
  bibsource = {dblp computer science bibliography, https://dblp.org},
  url       = {https://proceedings.neurips.cc/paper/2019/hash/bdbca288fee7f92f2bfa9f7012727740-Abstract.html},
}

@Misc{nvidia-xid-msg,
  author       = {NVIDIA},
  howpublished = {\url{https://docs.nvidia.com/deploy/xid-errors/index.html}},
  title        = {Xid Errors},
  year         = {2026},
}

@InProceedings{Zhang2025c,
  author    = {Shulai Zhang and Ao Xu and Quan Chen and Han Zhao and Weihao Cui and Zhen Wang and Yan Li and Limin Xiao and Minyi Guo},
  booktitle = {Proceedings of the 2025 {USENIX} Annual Technical Conference, {USENIX} {ATC} 2025, Boston, MA, USA, July 7-9, 2025},
  title     = {Efficient Performance-Aware {GPU} Sharing with Compatibility and Isolation through Kernel Space Interception},
  year      = {2025},
  editor    = {Deniz Altinb{\"{u}}ken and Ryan Stutsman},
  pages     = {1003--1019},
  publisher = {{USENIX} Association},
  bibsource = {dblp computer science bibliography, https://dblp.org},
  url       = {https://www.usenix.org/conference/atc25/presentation/zhang-shulai},
}

@InProceedings{Wu2020,
  author    = {Hao Wu and Wei Liu and Yifan Gong and Jiangming Jin},
  booktitle = {40th {IEEE} International Conference on Distributed Computing Systems, {ICDCS} 2020, Singapore, November 29 - December 1, 2020},
  title     = {Safe Process Quitting for {GPU} Multi-Process Service {(MPS)}},
  year      = {2020},
  pages     = {1169--1170},
  publisher = {{IEEE}},
  bibsource = {dblp computer science bibliography, https://dblp.org},
  doi       = {10.1109/ICDCS47774.2020.00125},
}

@Misc{cuda-runtime-types,
  author       = {NVIDIA},
  howpublished = {\url{https://docs.nvidia.com/cuda/cuda-runtime-api/group__CUDART__TYPES.html}},
  title        = {Data types used by {CUDA} Runtime},
  year         = {2025},
}

@inproceedings{DBLP:conf/asplos/ChenCZXFC0SHC26,
  author       = {Yukang Chen and
                  Weihao Cui and
                  Han Zhao and
                  Ziyi Xu and
                  Xiaoze Fan and
                  Xusheng Chen and
                  Yangjie Zhou and
                  Shixuan Sun and
                  Bingsheng He and
                  Quan Chen},
  editor       = {Benjamin C. Lee and
                  Harry Xu and
                  Mark Silberstein and
                  Bingyao Li},
  title        = {Towards High-Goodput {LLM} Serving with Prefill-decode Multiplexing},
  booktitle    = {Proceedings of the 31st {ACM} International Conference on Architectural
                  Support for Programming Languages and Operating Systems, Volume 2,
                  {ASPLOS} 2026, Pittsburgh, PA, USA, March 22-26, 2026},
  pages        = {2030--2047},
  publisher    = {{ACM}},
  year         = {2026},
  url          = {https://doi.org/10.1145/3779212.3790236},
  doi          = {10.1145/3779212.3790236},
  bibsource    = {dblp computer science bibliography, https://dblp.org}
}

@InProceedings{Bakita2025,
  author    = {Joshua Bakita and James H. Anderson},
  booktitle = {37th Euromicro Conference on Real-Time Systems, {ECRTS} 2025, July 8-11, 2025, Brussels, Belgium},
  title     = {Hardware Compute Partitioning on {NVIDIA} {GPUs} for Composable Systems},
  year      = {2025},
  editor    = {Renato Mancuso},
  pages     = {21:1--21:25},
  publisher = {Schloss Dagstuhl - Leibniz-Zentrum f{\"{u}}r Informatik},
  series    = {LIPIcs},
  volume    = {335},
  bibsource = {dblp computer science bibliography, https://dblp.org},
  doi       = {10.4230/LIPICS.ECRTS.2025.21},
}

@InProceedings{Guo2024,
  author    = {Yanan Guo and Zhenkai Zhang and Jun Yang},
  booktitle = {33rd {USENIX} Security Symposium, {USENIX} Security 2024, Philadelphia, PA, USA, August 14-16, 2024},
  title     = {{GPU} Memory Exploitation for Fun and Profit},
  year      = {2024},
  editor    = {Davide Balzarotti and Wenyuan Xu},
  publisher = {{USENIX} Association},
  bibsource = {dblp computer science bibliography, https://dblp.org},
  url       = {https://www.usenix.org/conference/usenixsecurity24/presentation/guo-yanan},
}

@Misc{nvidia-open-gpu-driver-610,
  author       = {NVIDIA},
  howpublished = {\url{https://github.com/NVIDIA/open-gpu-kernel-modules/tree/610.57.04}},
  title        = {{NVIDIA} {Linux} Open {GPU} Kernel Module Source, release 610.57.04},
  note         = {Tag \texttt{610.57.04}, commit \texttt{8d90872}},
  year         = {2026},
}

@Misc{nvidia-mig,
  author       = {NVIDIA},
  howpublished = {\url{https://www.nvidia.com/en-us/technologies/multi-instance-gpu/}},
  title        = {{Multi-Instance} {GPU} ({MIG})},
  year         = {2025},
}

@InProceedings{Coppock2025,
  author    = {Patrick H. Coppock and Brian Zhang and Eliot H. Solomon and Vasilis Kypriotis and Leon Yang and Bikash Sharma and Dan Schatzberg and Todd C. Mowry and Dimitrios Skarlatos},
  booktitle = {Proceedings of the {ACM} {SIGOPS} 31st Symposium on Operating Systems Principles, {SOSP} 2025, Lotte Hotel World, Seoul, Republic of Korea, October 13-16, 2025},
  title     = {{LithOS}: An Operating System for Efficient Machine Learning on {GPUs}},
  year      = {2025},
  editor    = {Youjip Won and Youngjin Kwon and Ding Yuan and Rebecca Isaacs},
  pages     = {1--17},
  publisher = {{ACM}},
  bibsource = {dblp computer science bibliography, https://dblp.org},
  doi       = {10.1145/3731569.3764818},
}

@Article{Schulman2017,
  author        = {John Schulman and Filip Wolski and Prafulla Dhariwal and Alec Radford and Oleg Klimov},
  journal       = {CoRR},
  title         = {Proximal Policy Optimization Algorithms},
  year          = {2017},
  volume        = {abs/1707.06347},
  archiveprefix = {arXiv},
  bibsource     = {dblp computer science bibliography, https://dblp.org},
  eprint        = {1707.06347},
  url           = {http://arxiv.org/abs/1707.06347},
}

@article{DBLP:journals/corr/abs-1906-00091,
  author       = {Maxim Naumov and
                  Dheevatsa Mudigere and
                  Hao{-}Jun Michael Shi and
                  Jianyu Huang and
                  Narayanan Sundaraman and
                  Jongsoo Park and
                  Xiaodong Wang and
                  Udit Gupta and
                  Carole{-}Jean Wu and
                  Alisson G. Azzolini and
                  Dmytro Dzhulgakov and
                  Andrey Mallevich and
                  Ilia Cherniavskii and
                  Yinghai Lu and
                  Raghuraman Krishnamoorthi and
                  Ansha Yu and
                  Volodymyr Kondratenko and
                  Stephanie Pereira and
                  Xianjie Chen and
                  Wenlin Chen and
                  Vijay Rao and
                  Bill Jia and
                  Liang Xiong and
                  Misha Smelyanskiy},
  title        = {Deep Learning Recommendation Model for Personalization and Recommendation
                  Systems},
  journal      = {CoRR},
  volume       = {abs/1906.00091},
  year         = {2019},
  url          = {http://arxiv.org/abs/1906.00091},
  eprinttype   = {arXiv},
  eprint       = {1906.00091},
  bibsource    = {dblp computer science bibliography, https://dblp.org}
}

@article{DBLP:journals/corr/abs-2505-09388,
  author       = {Qwen Team},
  title        = {Qwen3 Technical Report},
  journal      = {CoRR},
  volume       = {abs/2505.09388},
  year         = {2025},
  url          = {https://doi.org/10.48550/arXiv.2505.09388},
  doi          = {10.48550/ARXIV.2505.09388},
  eprinttype   = {arXiv},
  eprint       = {2505.09388},
  bibsource    = {dblp computer science bibliography, https://dblp.org}
}

@Article{Shukla2022,
  author        = {Dharma Shukla and Muthian Sivathanu and Srinidhi Viswanatha and Bhargav S. Gulavani and Rimma Nehme and Amey Agrawal and Chen Chen and Nipun Kwatra and Ramachandran Ramjee and Pankaj Sharma and Atul Katiyar and Vipul Modi and Vaibhav Sharma and Abhishek Singh and Shreshth Singhal and Kaustubh Welankar and Lu Xun and Ravi Anupindi and Karthik Elangovan and Hasibur Rahman and Zhou Lin and Rahul Seetharaman and Cheng Xu and Eddie Ailijiang and Suresh Krishnappa and Mark Russinovich},
  journal       = {CoRR},
  title         = {Singularity: Planet-Scale, Preemptive and Elastic Scheduling of {AI} Workloads},
  year          = {2022},
  volume        = {abs/2202.07848},
  archiveprefix = {arXiv},
  bibsource     = {dblp computer science bibliography, https://dblp.org},
  eprint        = {2202.07848},
  url           = {https://arxiv.org/abs/2202.07848},
}

@InProceedings{Kwon2023,
  author    = {Woosuk Kwon and Zhuohan Li and Siyuan Zhuang and Ying Sheng and Lianmin Zheng and Cody Hao Yu and Joseph Gonzalez and Hao Zhang and Ion Stoica},
  booktitle = {Proceedings of the 29th Symposium on Operating Systems Principles, {SOSP} 2023, Koblenz, Germany, October 23-26, 2023},
  title     = {Efficient Memory Management for Large Language Model Serving with {PagedAttention}},
  year      = {2023},
  editor    = {Jason Flinn and Margo I. Seltzer and Peter Druschel and Antoine Kaufmann and Jonathan Mace},
  pages     = {611--626},
  publisher = {{ACM}},
  bibsource = {dblp computer science bibliography, https://dblp.org},
  doi       = {10.1145/3600006.3613165},
}

@Misc{ptx-92-isa,
  author       = {NVIDIA},
  howpublished = {\url{https://docs.nvidia.com/cuda/parallel-thread-execution/}},
  title        = {Parallel Thread Execution {ISA} Version 9.2},
  year         = {2026},
}

@Misc{cuda-docs,
  author       = {NVIDIA},
  howpublished = {\url{https://docs.nvidia.com/cuda/}},
  title        = {{CUDA} Toolkit Documentation},
  year         = {2026},
}

@Misc{cuda-programming-guide,
  author       = {NVIDIA},
  howpublished = {\url{https://docs.nvidia.com/cuda/cuda-c-programming-guide/}},
  title        = {{CUDA C++} Programming Guide},
  year         = {2026},
}

@inproceedings{DBLP:conf/micro/VillaSNK19,
  author       = {Oreste Villa and
                  Mark Stephenson and
                  David W. Nellans and
                  Stephen W. Keckler},
  title        = {{NVBit}: {A} Dynamic Binary Instrumentation Framework for {NVIDIA} {GPUs}},
  booktitle    = {Proceedings of the 52nd Annual {IEEE/ACM} International Symposium
                  on Microarchitecture, {MICRO} 2019, Columbus, OH, USA, October 12-16,
                  2019},
  pages        = {372--383},
  publisher    = {{ACM}},
  year         = {2019},
  url          = {https://doi.org/10.1145/3352460.3358307},
  doi          = {10.1145/3352460.3358307},
  bibsource    = {dblp computer science bibliography, https://dblp.org}
}

@inproceedings{DBLP:conf/ccgrid/ReanoSD17,
  author       = {Carlos Rea{\~{n}}o and
                  Federico Silla and
                  Jos{\'{e}} Duato},
  title        = {Enhancing the {rCUDA} Remote {GPU} Virtualization Framework: from a
                  Prototype to a Production Solution},
  booktitle    = {Proceedings of the 17th {IEEE/ACM} International Symposium on Cluster,
                  Cloud and Grid Computing, {CCGRID} 2017, Madrid, Spain, May 14-17,
                  2017},
  pages        = {695--698},
  publisher    = {{IEEE} Computer Society / {ACM}},
  year         = {2017},
  url          = {https://doi.org/10.1109/CCGRID.2017.42},
  doi          = {10.1109/CCGRID.2017.42},
  bibsource    = {dblp computer science bibliography, https://dblp.org}
}

@article{DBLP:journals/corr/abs-2605-26461,
  author       = {Rixin Liu and
                  Xingqi Cui and
                  Kaijian Wang and
                  Xinheng Ding and
                  Zirui Liu and
                  Yuke Wang and
                  Jiarong Xing},
  title        = {Characterization-Guided {GPU} Fault Resilience in {NVIDIA} {MPS}},
  journal      = {CoRR},
  volume       = {abs/2605.26461},
  year         = {2026},
  url          = {https://doi.org/10.48550/arXiv.2605.26461},
  doi          = {10.48550/ARXIV.2605.26461},
  eprinttype   = {arXiv},
  eprint       = {2605.26461},
  bibsource    = {dblp computer science bibliography, https://dblp.org}
}

@inproceedings{YanKG26,
  author    = {Yuang Yan and Ian Karlin and Ryan Grant},
  title     = {Revealing {NVIDIA} Closed-Source Driver Command Streams for {CPU--GPU} Runtime Behavior Insight},
  booktitle = {Proceedings of the 55th International Conference on Parallel Processing (ICPP '26)},
  year      = {2026},
  pages     = {650--660},
  publisher = {Association for Computing Machinery},
  address   = {Singapore},
  url       = {https://dblp.org/rec/conf/icpp/YanKG26}
}

@inproceedings{Bullet2026,
  author    = {Zejia Lin and Hongxin Xu and Guanyi Chen and Zhiguang Chen and Yutong Lu and Xianwei Zhang},
  title     = {Bullet: Boosting {GPU} Utilization for {LLM} Serving via Dynamic Spatial-Temporal Orchestration},
  booktitle = {Proceedings of the 31st {ACM} International Conference on Architectural Support for Programming Languages and Operating Systems, Volume 2, {ASPLOS} 2026},
  pages     = {290--306},
  publisher = {{ACM}},
  year      = {2026},
  doi       = {10.1145/3779212.3790135}
}

@inproceedings{muShare2026,
  author    = {Wenhao Huang and Zhaolin Duan and Laiping Zhao and Yuhao Zhang and Yanjie Wang and Yiming Li and Yihan Wang and Yichi Chen and Zhihang Tang and Kang Chen and Deze Zeng and Wenxin Li and Keqiu Li},
  title     = {{$\mu$Share}: Non-Intrusive Kernel Co-Locating on {NVIDIA} {GPUs}},
  booktitle = {{IEEE} International Symposium on High Performance Computer Architecture, {HPCA} 2026},
  pages     = {1--14},
  publisher = {{IEEE}},
  year      = {2026},
  doi       = {10.1109/HPCA68181.2026.11408561}
}

@article{Cricket2021,
  author    = {Niklas Eiling and Jonas Baude and Stefan Lankes and Antonello Monti},
  title     = {Cricket: A Virtualization Layer for Distributed Execution of {CUDA} Applications with Checkpoint/Restart Support},
  journal   = {Concurrency and Computation: Practice and Experience},
  volume    = {34},
  number    = {14},
  year      = {2022},
  doi       = {10.1002/cpe.6474}
}

@article{vCUDA2012,
  author    = {Lin Shi and Hao Chen and Jianhua Sun and Kenli Li},
  title     = {{vCUDA}: {GPU}-Accelerated High-Performance Computing in Virtual Machines},
  journal   = {{IEEE} Transactions on Computers},
  volume    = {61},
  number    = {6},
  pages     = {804--816},
  year      = {2012},
  doi       = {10.1109/TC.2011.112}
}

@misc{nvidia-open-gpu-doc,
  author       = {{NVIDIA}},
  title        = {open-gpu-doc: Class headers for {Ampere} host ({clc56f.h}) and compute {QMD} ({clc6c0qmd.h})},
  howpublished = {\url{https://github.com/NVIDIA/open-gpu-doc}},
  note         = {Accessed 2026-11-30}
}

@InProceedings{Lo2015Heracles,
  author    = {David Lo and Liqun Cheng and Rama Govindaraju and Parthasarathy Ranganathan and Christos Kozyrakis},
  booktitle = {Proceedings of the 42nd Annual International Symposium on Computer Architecture, {ISCA} 2015, Portland, OR, USA, June 13-17, 2015},
  title     = {Heracles: Improving Resource Efficiency at Scale},
  year      = {2015},
  pages     = {450--462},
  publisher = {{ACM}},
  doi       = {10.1145/2749469.2749475},
}

@inproceedings{Zhao2025Tally,
  author       = {Wei Zhao and
                  Anand Jayarajan and
                  Gennady Pekhimenko},
  title        = {Tally: Non-Intrusive Performance Isolation for Concurrent Deep Learning
                  Workloads},
  booktitle    = {{ASPLOS} '25: Proceedings of the 30th {ACM} International Conference
                  on Architectural Support for Programming Languages and Operating Systems,
                  Volume 1, Rotterdam, The Netherlands, 30 March 2025 - 4 April 2025},
  pages        = {1052--1068},
  publisher    = {{ACM}},
  year         = {2025},
  doi          = {10.1145/3669940.3707282},
  bibsource    = {dblp computer science bibliography, https://dblp.org},
}

@inproceedings{Shen2025XSched,
  author       = {Weihang Shen and
                  Mingcong Han and
                  Jialong Liu and
                  Rong Chen and
                  Haibo Chen},
  title        = {{XSched}: Preemptive Scheduling for Diverse {XPUs}},
  booktitle    = {19th {USENIX} Symposium on Operating Systems Design and Implementation
                  ({OSDI} 2025)},
  pages        = {671--692},
  publisher    = {{USENIX} Association},
  year         = {2025},
  url          = {https://www.usenix.org/conference/osdi25/presentation/shen-weihang},
  bibsource    = {dblp computer science bibliography, https://dblp.org},
}

@inproceedings{Kato2012Gdev,
  author       = {Shinpei Kato and
                  Michael McThrow and
                  Carlos Maltzahn and
                  Scott A. Brandt},
  title        = {Gdev: First-Class {GPU} Resource Management in the Operating System},
  booktitle    = {2012 {USENIX} Annual Technical Conference ({USENIX} {ATC} 12), Boston,
                  MA, USA, June 13-15, 2012},
  pages        = {401--412},
  publisher    = {{USENIX} Association},
  year         = {2012},
  url          = {https://www.usenix.org/conference/atc12/technical-sessions/presentation/kato},
  bibsource    = {dblp computer science bibliography, https://dblp.org},
}

@inproceedings{Suzuki2014GPUvm,
  author       = {Yusuke Suzuki and
                  Shinpei Kato and
                  Hiroshi Yamada and
                  Kenji Kono},
  title        = {{GPUvm}: Why Not Virtualizing {GPUs} at the Hypervisor?},
  booktitle    = {2014 {USENIX} Annual Technical Conference ({USENIX} {ATC} 14), Philadelphia,
                  PA, USA, June 19-20, 2014},
  pages        = {109--120},
  publisher    = {{USENIX} Association},
  year         = {2014},
  url          = {https://www.usenix.org/conference/atc14/technical-sessions/presentation/suzuki},
  bibsource    = {dblp computer science bibliography, https://dblp.org},
}

@inproceedings{Menychtas2014NEON,
  author       = {Kostas Menychtas and
                  Kai Shen and
                  Michael L. Scott},
  title        = {Disengaged Scheduling for Fair, Protected Access to Fast Computational
                  Accelerators},
  booktitle    = {Proceedings of the 19th International Conference on Architectural Support
                  for Programming Languages and Operating Systems, {ASPLOS} 2014, Salt
                  Lake City, UT, USA, March 1-5, 2014},
  pages        = {301--316},
  publisher    = {{ACM}},
  year         = {2014},
  doi          = {10.1145/2541940.2541963},
  bibsource    = {dblp computer science bibliography, https://dblp.org},
}

@inproceedings{Li2022MISO,
  author       = {Baolin Li and
                  Tirthak Patel and
                  Siddharth Samsi and
                  Vijay Gadepally and
                  Devesh Tiwari},
  title        = {{MISO}: Exploiting Multi-Instance {GPU} Capability on Multi-Tenant
                  {GPU} Clusters},
  booktitle    = {{SoCC} '22: Proceedings of the 13th {ACM} Symposium on Cloud Computing,
                  San Francisco, CA, USA, November 7-10, 2022},
  pages        = {173--189},
  publisher    = {{ACM}},
  year         = {2022},
  url          = {https://doi.org/10.1145/3542929.3563510},
  doi          = {10.1145/3542929.3563510},
  bibsource    = {dblp computer science bibliography, https://dblp.org},
}

@inproceedings{DBLP:conf/uss/Vahldiek-Oberwagner19,
  author       = {Anjo Vahldiek{-}Oberwagner and
                  Eslam Elnikety and
                  Nuno O. Duarte and
                  Michael Sammler and
                  Peter Druschel and
                  Deepak Garg},
  editor       = {Nadia Heninger and
                  Patrick Traynor},
  title        = {{ERIM}: Secure, Efficient In-process Isolation with Protection Keys
                  ({MPK})},
  booktitle    = {28th {USENIX} Security Symposium, {USENIX} Security 2019, Santa Clara,
                  CA, USA, August 14-16, 2019},
  pages        = {1221--1238},
  publisher    = {{USENIX} Association},
  year         = {2019},
  url          = {https://www.usenix.org/conference/usenixsecurity19/presentation/vahldiek-oberwagner},
  bibsource    = {dblp computer science bibliography, https://dblp.org},
}

@inproceedings{DBLP:conf/pldi/TilletKC19,
  author       = {Philippe Tillet and
                  Hsiang{-}Tsung Kung and
                  David D. Cox},
  title        = {Triton: an intermediate language and compiler for tiled neural network
                  computations},
  booktitle    = {Proceedings of the 2019 {ACM} {SIGPLAN} International Workshop on
                  Machine Learning and Programming Languages, {MAPL@PLDI} 2019, Phoenix,
                  AZ, USA, June 22, 2019},
  pages        = {10--19},
  publisher    = {{ACM}},
  year         = {2019},
  url          = {https://doi.org/10.1145/3315777.3319934},
  doi          = {10.1145/3315777.3319934},
  bibsource    = {dblp computer science bibliography, https://dblp.org},
}

@article{DBLP:journals/corr/SimonyanZ14a,
  author       = {Karen Simonyan and
                  Andrew Zisserman},
  title        = {Very Deep Convolutional Networks for Large-Scale Image Recognition},
  journal      = {CoRR},
  volume       = {abs/1409.1556},
  year         = {2014},
  url          = {http://arxiv.org/abs/1409.1556},
  eprinttype   = {arXiv},
  eprint       = {1409.1556},
  bibsource    = {dblp computer science bibliography, https://dblp.org},
}

@inproceedings{Hedayati2019Hodor,
  author       = {Mohammad Hedayati and
                  Spyridoula Gravani and
                  Ethan Johnson and
                  John Criswell and
                  Michael L. Scott and
                  Kai Shen and
                  Mike Marty},
  title        = {Hodor: Intra-process isolation for high-throughput data plane libraries},
  booktitle    = {2019 {USENIX} Annual Technical Conference ({USENIX} {ATC} 19)},
  pages        = {489--504},
  publisher    = {{USENIX} Association},
  year         = {2019},
}

@inproceedings{Narayan2020RLBox,
  author       = {Shravan Narayan and
                  Craig Disselkoen and
                  Tal Garfinkel and
                  Nathan Froyd and
                  Eric Rahm and
                  Sorin Lerner and
                  Hovav Shacham and
                  Deian Stefan},
  title        = {Retrofitting fine grain isolation in the {Firefox} renderer},
  booktitle    = {29th {USENIX} Security Symposium ({USENIX} Security 20)},
  pages        = {699--716},
  publisher    = {{USENIX} Association},
  year         = {2020},
}

@inproceedings{Litton2016lwC,
  author       = {James Litton and
                  Anjo Vahldiek{-}Oberwagner and
                  Eslam Elnikety and
                  Deepak Garg and
                  Bobby Bhattacharjee and
                  Peter Druschel},
  title        = {Light-weight contexts: An {OS} abstraction for safety and performance},
  booktitle    = {12th {USENIX} Symposium on Operating Systems Design and Implementation ({OSDI} 16)},
  pages        = {49--64},
  publisher    = {{USENIX} Association},
  year         = {2016},
}

@inproceedings{Wang2025BurstGPT,
  author       = {Yuxin Wang and
                  Yuhan Chen and
                  Zeyu Li and
                  Xueze Kang and
                  Yuchu Fang and
                  Yeju Zhou and
                  Yang Zheng and
                  Zhenheng Tang and
                  Xin He and
                  Rui Guo and
                  Xin Wang and
                  Qiang Wang and
                  Amelie Chi Zhou and
                  Xiaowen Chu},
  title        = {{BurstGPT}: A Real-World Workload Dataset to Optimize {LLM} Serving Systems},
  booktitle    = {Proceedings of the 31st {ACM} {SIGKDD} Conference on Knowledge Discovery and Data Mining V.2 ({KDD} '25)},
  year         = {2025},
  publisher    = {{ACM}},
  doi          = {10.1145/3711896.3737413},
}
